\documentclass[11pt,letterpaper]{article}

\usepackage{amsmath,amssymb,amsthm}
\usepackage{nicefrac,bm,xspace}
\usepackage[dvipsnames]{xcolor}
\usepackage{graphicx}
\usepackage[margin=1in]{geometry}
\usepackage{enumitem,parskip}
\usepackage[ruled,vlined,linesnumbered,algonl,procnumbered]{algorithm2e}
\SetEndCharOfAlgoLine{}
\definecolor{DarkPowderBlue}{rgb}{0.0,0.2,0.6}
\SetKwComment{Comment}{\footnotesize$\triangleright$\ }{}

\SetCommentSty{mycommfont}
\usepackage[font=small,labelfont=bf]{caption}
\usepackage{thmtools,thm-restate}
\usepackage[numbers]{natbib}
\usepackage[linktocpage=true,breaklinks,colorlinks,citecolor=Blue,linkcolor=BrickRed,psdextra,hypertexnames=false]{hyperref}
\usepackage{cleveref}
\allowdisplaybreaks

\title{\textmd{\bf Nearly Tight Bounds for Asymmetric Trading Prophets via Two-Sided OCRS}}

\date{}
\author{
Gagan Aggarwal\thanks{Google Research (\texttt{gagana@google.com}). }
\and
Anupam Gupta\thanks{Department of Computer Science, New York
  University and Google Research. (\texttt{anupam.g@nyu.edu}). Supported in part by NSF awards CCF-2422926 and CCF-2608359.}
\and
Yifan Wang\thanks{Google Research  (\texttt{litcwyf@google.com}).}
\and
Mingfei Zhao\thanks{Google Research (\texttt{mingfei@google.com}).}
}

\newtheorem{Theorem}{Theorem}[section]
\newtheorem{Lemma}[Theorem]{Lemma}

\newtheorem{Corollary}[Theorem]{Corollary}
\Crefname{Theorem}{Theorem}{Theorems}
\Crefname{Lemma}{Lemma}{Lemmas}
\Crefname{Claim}{Claim}{Claims}
\Crefname{Corollary}{Corollary}{Corollaries}

\newcommand{\opt}{\mathsf{Opt}}
\newcommand{\alg}{\mathsf{Alg}}
\newcommand{\F}{\mathcal{F}}
\newcommand{\E}{\mathbb{E}}
\newcommand{\one}{\mathbf{1}}
\renewcommand{\Pr}[2][]{\mbox{\rm\bf Pr}_{#1}\left[#2\right]}
\newcommand{\bluemath}[1]{{\color{blue}{\bm #1}}}
\newcommand{\pr}{\mathbf{Pr}}
\newcommand{\D}{\mathcal{D}}
\newcommand{\poly}{\mathsf{poly}}
\newcommand{\eps}{\varepsilon}
\newcommand{\sse}{\subseteq}
\newcommand{\lp}{{\mathsf{LP}}}
\newcommand{\nf}{\nicefrac}
\newcommand{\GTP}{{\textsf{ATP}}\xspace}
\newcommand{\ATP}{\GTP}
\newcommand{\buymarg}{q^b}
\newcommand{\sellmarg}{q^s}
\newcommand{\matchvar}{x}
\newcommand{\prelpsol}{x^\circ}
\newcommand{\stack}{\mathsf{St}}
\newcommand{\pieces}{\mathcal{P}}
\newcommand{\remmass}{\eta}
\newcommand{\layerlevel}{\rho}
\newcommand{\horizon}{T}
\newcommand{\numactions}{n}
\newcommand{\atpcap}{B}
\newcommand{\atpinv}{B_0}
\newcommand{\atpdist}{\mathcal{D}}
\newcommand{\requestprob}{p}
\newcommand{\buyprice}{b}
\newcommand{\sellprice}{s}
\newcommand{\atpfracinv}{R}
\newcommand{\atpcompfracinv}{\widetilde R}
\newcommand{\atptargetdist}{\widetilde\pi}
\newcommand{\atptargetcdf}{\widetilde F}
\newcommand{\atptargetmean}{\mu}
\newcommand{\ocrscap}{B}
\newcommand{\ocrsdist}{\Delta}
\newcommand{\ocrsfracinv}{R}
\newcommand{\ocrscompfracinv}{\widetilde R}
\newcommand{\ocrsrealinv}{R'}
\newcommand{\decprob}[1]{\delta_{#1}^{-}}
\newcommand{\incprob}[1]{\delta_{#1}^{+}}
\newcommand{\netprob}[1]{\delta_{#1}}
\newcommand{\unitinv}{h}
\newcommand{\largeinv}{h}
\newcommand{\ocrscompressfactor}{\lambda}
\newcommand{\ocrswindow}{W}
\newcommand{\ocrsbasedist}{\phi}
\newcommand{\ocrsrawdist}{\pi}
\newcommand{\ocrsrawcdf}{F}
\newcommand{\ocrstargetdist}{\widetilde\pi}
\newcommand{\ocrstargetcdf}{\widetilde F}
\newcommand{\ocrstargetmean}{\mu}
\newcommand{\universe}{U}

\hypersetup{
  pdftitle={Nearly Tight Bounds for Asymmetric Trading Prophets via Two-Sided OCRS},
  pdfauthor={Gagan Aggarwal, Anupam Gupta, Yifan Wang, Mingfei Zhao}
}

\begin{document}

\maketitle

\begin{abstract}
The Asymmetric Trading Prophet (ATP) is a model initiated by Aggarwal, Gupta, Wang, and Zhao (EC'26), which challenges an online trader to maximize profit by buying and selling assets under stochastic prices and capacity constraints, generalizing classical prophet inequalities to markets with distinct, potentially correlated buy and sell prices . In this paper, we establish improved and nearly tight competitive bounds for the ATP problem across both small and large capacity regimes. For the unit-capacity setting with one initial item, we provide an optimal $3$-competitive algorithm that matches the existing lower bound, improving upon the best known ratio of $22$. For the general large-capacity setting, we establish the first competitive ratio bound of $1 + O(\sqrt{\log B_0 / B_0})$ when price tuples are non i.i.d., where the ratio is nearly tight up to a polylogarithmic factor.

The results are obtained through a reduction from a new framework of Two-Sided Online Contention Resolution Schemes (OCRS), where, unlike traditional models where resources are only ever depleted, actions carry signs that can either consume or restore available capacity.

\end{abstract}

\section{Introduction}
\label{sec:introduction}

Sequential trading in dynamic markets requires a delicate balance: a trader must acquire inventory when costs are favorable and strategically liquidate it when lucrative opportunities arise. The ``Trading Prophet'' framework proposed by Correa et al.~\cite{CCDHOS-EC23} mathematically formalizes this challenge by bridging optimal stopping theory with dynamic inventory management. In this model, an online trader with finite storage capacity observes a sequence of prices and makes irrevocable, real-time decisions to buy, sell, or skip. The objective is to design online algorithms that maximize profit in competition with an offline prophet—a benchmark equipped with perfect foresight of all future price realizations.

Early investigations into this model primarily assumed a centralized market structure, where a single, unified market price dictates both buying and selling at any given time \cite{CCDHOS-EC23, azar2026trading}. However, many real-world environments—such as dealer networks, over-the-counter markets, and used-goods trading—operate under a fundamentally different structure. In these decentralized settings, a trader acts as a market-maker interacting with a stream of distinct individuals, each possessing private valuations. Consequently, the cost to acquire an asset from a seller and the revenue from selling it to a buyer can be completely decoupled. To capture this reality, a recent work by Aggarwal et al.~\cite{asymmetric-trading-prophets} introduced the \emph{Asymmetric Trading Prophet} (ATP) problem, where the trader is instead presented with a potentially correlated price tuple $(b_t, s_t)$ at each timestep.

Formally, the decision-making process proceeds as follows. A trader with a maximum storage capacity of $B$ items begins with an initial inventory of $B_0$ items. Over a horizon of $T$ sequential requests, the trader observes a price tuple $(b_t, s_t)$ at each timestep drawn from a known joint distribution. Upon seeing the prices, the trader must irrevocably choose exactly one of three actions: (1) Buy a single copy at cost $b_t$ (provided their current inventory is strictly less than $B$); (2) Sell a single copy for revenue $s_t$ (provided they have at least one item in stock); (3) Or skip the request and do nothing. The ultimate goal is to maximize expected total profit—calculated as total sales revenue minus total purchase costs—relative to the optimal offline algorithm.

While initial studies on the ATP problem successfully established the
first theoretical guarantees for these decentralized markets, there
remained a significant gap between the achievable competitive ratios
of the algorithms and the theoretical limits (hardness bounds) of the
problem. For example, when a trader is constrained to a unit capacity,
previous algorithms guarantee a competitive ratio of $\nf1{22}$ (or
$\nf14$ for i.i.d.\ price tuples), provided that the trader has one initial inventory\footnote{We remark that when the trader has no initial inventory, no finite competitive ratio is achievable, as there exist ATP instances where there offline profit is positive, but any online algorithm has zero profit (e.g., see Theorem 1.1 of \cite{asymmetric-trading-prophets}). Therefore, we assume the trader has at least $B_0 \geq 1$ initial inventory throughout the paper.}, leaving a gap between these results
and the known impossibility bound of $\nf1{3}$. Furthermore, in settings where the trader has a large capacity, an upper bound on the competitive ratio is only known for the i.i.d.\ case (with a competitive ratio of $1 + O(\log B_0 / \sqrt{B_0})$), leaving the general non-i.i.d.\ settings entirely open.

In this paper, we revisit the Asymmetric Trading Prophet problem and establish new, nearly tight competitive bounds that substantially close these gaps. Our results are summarized in \Cref{tab:results}.

\newcommand{\makecell}[1]{#1}

\begin{table}[tbh]
\centering
\renewcommand{\arraystretch}{1.6}
\resizebox{\textwidth}{!}{\begin{tabular}{c|c|c|c}
    \hline
    & \textbf{Upper Bound: Prior Works} & \textbf{Upper Bound: This Paper} & \textbf{Lower Bound}
    \\

    \hline
    I.I.D., Unit Capacity
    & \makecell{$4$ \cite{asymmetric-trading-prophets}}
    & \makecell{$\bluemath{3} ~~~(\downarrow)$}
    & \makecell{$1.34$ \cite{CFHOV-EC17}}
    \\
    Non-I.I.D., Unit Capacity
    & \makecell{$22$ \cite{asymmetric-trading-prophets}}
    & \makecell{$\bluemath{3}$ (\Cref{thm:ATP_unit_capacity})}
    & {\makecell{$3$ \cite{azar2026trading}}}
    \\
    I.I.D., Large Capacity
    & \makecell{${1 + O(\log B_0/\sqrt{B_0})}$
      \cite{asymmetric-trading-prophets}}
    & \makecell{$\bluemath{1 + O(\sqrt{\log B_0/B_0})} ~~ (\downarrow)$}
    & \makecell{${1 + \Omega(1/\sqrt{B_0})}$ \cite{asymmetric-trading-prophets}}
    \\
    Non-I.I.D., Large Capacity
    & no previous results
    & \makecell{$\bluemath{1 + O(\sqrt{\log B_0/B_0})}$
      (\Cref{thm:ATP_large_capacity})}
    & \makecell{${1 + \Omega(1/\sqrt{B_0})}~~~(\uparrow)$}
    \\
    \hline
    \end{tabular}}
\caption{The achievable competitive ratios of the asymmetric trading
  prophet problem. All results assume $B_0 \geq 1$. $(\uparrow)$ or $(\downarrow)$ means the upper bound result is implied by a more general setting or the lower bound example is constructed in a more restrictive setting.}
\label{tab:results}
\end{table}

\vspace{0.5em} \noindent \textbf{Unit-Capacity ATP.} For any unit-capacity ATP instance with a unit initial inventory ($B = B_0 = 1$), we present an online algorithm that guarantees an expected profit of at least $\nf1{3}$ of the offline optimal profit. This result improves upon the prior bounds of $\nf1{22}$ (for non-i.i.d.) and $\nf14$ (for i.i.d.); moreover, it is optimal, matching the existing theoretical lower bound of $\nf1{3}$ for the non-i.i.d.\ setting provided in \cite{azar2026trading}.

\begin{Theorem}\label{thm:ATP_unit_capacity}
For any unit-capacity ATP instance with one initial inventory $(B_0=1)$, there exists an online algorithm that achieves profit at least $\frac{1}{3}$ of the offline optimal.
\end{Theorem}

\vspace{0.5em} \noindent \textbf{Large-Capacity ATP.} For general ATP problems with an initial inventory $B_0 \ge 1$, we develop an algorithm that achieves a competitive ratio of $1 + O(\sqrt{\log B_0 / B_0})$ for non i.i.d.\ setting. The bound nearly matches the known lower bound up to a polylogarithmic factor, and improves upon the previous competitive ratio $1 + O(\log B_0 / \sqrt{B_0})$ for the i.i.d.\ case.

\begin{Theorem}\label{thm:ATP_large_capacity}
For any ATP problem with initial inventory $B_0\geq 1$ and capacity $B\geq B_0$, there exists an online algorithm that achieves profit at least ${1 - O(\sqrt{\log B_0/B_0})}$ fraction of the offline optimal.
\end{Theorem}

\subsection{Our Techniques}

In this section we describe our techniques to achieve the main results. For expositional clarity, we focus on the Bernoulli version of the ATP problem, where each request $t$ realizes the price tuple $(b_t,s_t)$ with probability $p_t$, and realizes a trivial ``no-action'' tuple $(+\infty,0)$ otherwise. This restriction already captures the main difficulty of the asymmetric model, and the proofs we present in the main body of the paper are also with such assumption. We refer the readers to \Cref{sec:atp-general} for proofs of general distributions.

\vspace{0.5em} \noindent \textbf{Reducing ATP to Two-Sided OCRS.} To solve our problem, the main technical tool we introduce in the paper is a \emph{two-sided online contention resolution scheme (OCRS)}. Below we first give a brief introduction, and we refer the readers to \Cref{subsec:prelim-two-sided-ocrs} for a formal definition.

In a classical OCRS for a rank-$B$ uniform matroid, active elements arrive online and accepting an element consumes one unit of capacity. In contrast, trading is inherently two-sided: accepting an action may either increase or decrease the inventory, and the algorithm must respect both the lower and upper inventory constraints. Our two-sided OCRS captures this behavior by introducing two separate active actions \emph{decrement} and \emph{increment}.  A two-sided OCRS instance is given an initial fractional inventory $R_0 \in [0, B]$ and increment probabilities $\delta_t^+$ and decrement probabilities $\delta_t^-$. We also define the fractional inventory path\footnote{We remark that the fractional inventory path we defined here is for a fixed ordering known by the algorithm; in \Cref{subsec:prelim-two-sided-ocrs}, we will generalize the definition to a possibly adversarial order that the algorithm does not know in advance.}
$$
R_t ~:=~ R_0 + \sum_{\tau \leq t} \left(\delta_t^+ - \delta_t^-\right)
$$
that satisfies $R_t \in [0, B]$.
The algorithm can choose an initial inventory from inside $\{0, 1, \cdots, B\}$. At time step $t$, the action is realized as increment or decrement with probability $\delta_t^+$ or $\delta_t^-$ respectively. Accepting an increment action increases the realized inventory by 1, while accepting a decrement action decreases it; the algorithm must keep the realized inventory inside $\{0,1,\ldots,B\}$ on every realization.  Selectability is then required for both active actions: an \emph{$\alpha$-selectable} scheme accepts each realized increment and each realized decrement with probability at least $\alpha$, conditional on that action being realized. Furthermore, in this paper, we also define an \emph{exactly $\alpha$-selectable} scheme to be an algorithm that accepts each realized increment and decrement with probability \emph{exactly} $\alpha$. We will show later that this exactly selectability is crucial for our ATP to OCRS reduction.

Next, we explain how the two-sided OCRS framework connects to the ATP problem. Starting from the natural LP relaxation of an ATP instance (see \Cref{par:bernoulli-atp-lp} for a formal definition), let $x^*$ be an optimal fractional solution, where the variable $x^*_{i,j}$ represents fractional inventory bought at time $i$ and sold at a later time $j$, with the initial inventory represented by the dummy buy index $0$. Let
$$
q^b_t=\sum_{j>t}x^*_{t,j}
\qquad\text{and}\qquad
q^s_t=\sum_{i<t}x^*_{i,t}
$$
denote the fractional buy and sell at time $t$ following the LP solution $x^*$. The feasible constraint $q^b_t+q^s_t\le p_t \leq 1$ allows us to view each request in an ATP instance as an action in two-sided OCRS: with probability $q^b_t$ it is an increment action, with probability $q^s_t$ it is a decrement action, and otherwise it is inactive.

Now we show how to convert an algorithm for two-sided OCRS into an algorithm for ATP. Given an OCRS algorithm, the trading algorithm simply follows the OCRS decisions: an accepted decrement action is implemented as a sell at price $s_t$, and an accepted increment action is implemented as a buy at price $b_t$. To obtain the performance guarantee for the ATP algorithm, we note that the \emph{exact selectability} is crucial here: since sells contribute positively and buys contribute negatively to profit, an exact $\alpha$-selectability scales both the sell revenue and the buy cost by the same factor $\alpha$, guaranteeing that the expected profit to be exactly $\alpha$ times the LP objective of $x^*$. Since the LP is a relaxation of the offline optimum, an exactly $\alpha$-selectable two-sided OCRS yields an $\nf1\alpha$-competitive online algorithm.

In the following, we will show how to design a $\nf{1}{3}$-exactly selectable OCRS for unit-capacity two-sided OCRS, which immediately implies a $\nf{1}{3}$-competitve algorithm for unit-capacity ATP. For large capacity, however, we are only able to obtain a $(1 - O(\sqrt{\log B/B})$-selectable OCRS without exactness. We will show late that an extra step to refine the optimal LP solution $x^*$ is sufficient to bypass the absence of exactness.

\vspace{0.5em} \noindent \textbf{Unit-Capacity Two-Sided OCRS.} We first introduce the ideas for designing an exactly $\nf1{3}$-selectable two-sided OCRS in the unit-capacity setting. Our algorithm starts from the fractional inventory path $R_t \in [0, 1]$.  The high-level idea is to prescribe, for every step $t$, a target distribution of the realized inventory, which is a function of $R_t$, and then choose the online transition probabilities so that the algorithm exactly follows these distributions. For unit capacity, we use notation $\widetilde{R}_t$ to represent the probability that the inventory is $1$ after step $t$. We first note that simply choosing $\widetilde{R}_t$ to be $R_t$ is not feasible, since in the extremely unlucky case where $R_t=1>R_{t+1}$ for some $t$ yet the realized action is increment at $t+1$, it's impossible to sell the item to make the inventory distribution follow $R_{t+1}$. Instead we scale $R_t$ to make sure the target inventory distribution $\widetilde{R}_t$ stays away from the dangerous boundaries 0 and 1. Formally $\widetilde R_t=\frac{1+R_t}{3}$, so that $\widetilde R_t\in[\nf1{3},\nf2{3}]$. We choose proper transition probabilities so that the probability of holding one unit after time $t$ follows from $\widetilde R_t$. And more importantly, every realized decrement action and every realized increment action is accepted with probability exactly $\nf1{3}$. This gives an exactly $\nf1{3}$-selectable two-sided OCRS, and hence a $3$-competitive algorithm for Bernoulli unit-capacity ATP.

\vspace{0.5em} \noindent \textbf{Large Capacity Two-Sided OCRS.}
The construction of a two-sided OCRS in the large capacity setting follows the same high-level principle: instead of making local decisions directly, we first prescribe a target distribution for the realized inventory after each step, and then choose transition probabilities so that the expected inventory level induced by the online algorithm follows these distributions.

Recall that $R_t\in[0, B]$ denotes the fractional inventory level. We define a distribution $\widetilde{\pi}_t$ under support $\{0, 1, ..., B\}$ from the single number $R_t$. Similarly to the unit capacity setting, to avoid hitting the inventory boundaries, we first compress the interval $[0, B]$ to $[\eps B, (1-\eps)B]$ by defining $\widetilde R_t=\lambda R_t+\eps B$ where $\eps=\sqrt{\log B / B}$, $\lambda = 1-2\eps$. We then define the target inventory distribution centered around $\widetilde R_t$. The base distribution is a discrete Laplace distribution on $\mathbb Z$, with exponentially decaying tails. And we perform appropriate rounding and truncation to guarantee that the final value stays in $\{0, 1, ..., B\}$.

The online OCRS algorithm is then defined by the requirement that the inventory after time $t$ has distribution exactly $\widetilde \pi_t$: Given the current inventory level, the algorithm accepts the action with the probability needed to move the CDF from the previous target distribution $\widetilde{\pi}_{t-1}$ toward the next target distribution $\widetilde{\pi}_{t}$ obtained after accounting for this action. The choice of the truncated discrete Laplace family guarantees that these probabilities are well-defined. This gives a $1-O\big(\sqrt{\log B / B}\big)$-selectable two-sided OCRS for large capacity.

\vspace{0.5em} \noindent \textbf{Stack Rematching for Large Capacity ATP.} Note that unlike the unit-capacity case, the OCRS for large capacity is not exactly selectable. Therefore, it cannot be plugged into the ATP reduction as a black box: A lower bound on the probability of accepting sell actions is beneficial, but for buy actions we also need to control the probability of paying the buying cost from above. If buy and sell probabilities are scaled by slightly different factors, even a small imbalance can accumulate over time and dominate the desired $O\big(\sqrt{\log B_0/B_0}\big)$ loss.

To overcome this issue, we refine the LP solution before applying the rounding scheme. After solving the LP relaxation, we rematch the fractional buys and sells using a stack. We scan the requests in chronological order. At each time $t$, we first match the fractional sell $q^s_t$ by popping previously bought fractional inventory from the stack; then we push the fractional buy $q^b_t$ onto the stack. This rematching preserves the fractional buy and sell of the LP solution, and hence preserves the LP objective. Its purpose is instead structural: every infinitesimal unit of fractional inventory is now associated with a common inventory interval.

This stack structure restores the exact scaling property needed for the ATP objective. In the large-capacity OCRS, the probability assigned to a transition depends only on the change in the truncated target mean over the corresponding inventory interval. Therefore, for each matched infinitesimal buy-sell pair, the buy and the sell are rounded using the same interval and hence the same scaling factor. Although this factor may vary across different inventory intervals, it is shared within each matched pair and is at least $1-O\big(\sqrt{\log B_0/B_0}\big)$.\footnote{Note that this is smaller than the selectability ratio $1-O(\sqrt{\log B/B})$ that we prove for two-sided OCRS.} As a result, the profit contribution of every nonnegative matched pair is preserved up to this common multiplicative factor.

\subsection{Related Works}
\paragraph{Trading Prophets and Asymmetric Trading Prophets.}
The foundational framework of \textit{Trading Prophets} was introduced by \cite{CCDHOS-EC23}, who studied an online trader maximizing profit against an offline prophet under a single unified market price. Subsequent research expanded this model to multiple stocks and matroid constraints \cite{rajput2025trading}, environments with initial inventory \cite{azar2026trading}, and fully adversarial settings with bid-ask spreads \cite{azar2025competitive}. Most closely related to our work is the recent formulation of the Asymmetric Trading Prophet (ATP) problem by \cite{asymmetric-trading-prophets}, which strictly generalized earlier models by allowing distinct, potentially correlated buy and sell prices at each timestep. While \cite{asymmetric-trading-prophets} successfully established the first theoretical guarantees for decentralized markets, there remained a substantial gap between their achievable competitive ratios (e.g., $1/22$ for non-i.i.d.\ unit capacity) and the theoretical hardness limits. Our work directly builds upon their model and substantially closes these gaps, establishing optimal and nearly tight competitive bounds across both small and large capacity regimes.

\paragraph{Online Contention Resolution Schemes.}
To convert fractional LP solutions into implementable online policies, we rely on the framework of Online Contention Resolution Schemes (OCRS). The OCRS framework was formally introduced by \cite{FSZ-SODA16}, (extending offline schemes from \cite{ChekuriVZ14}, and also implicitly applied in \cite{alaei2014bayesian}), OCRS has become a ubiquitous tool in online stochastic optimization, with applications in submodular maximization~\cite{lee2018online, STW-SODA26}, stochastic matching~\cite{adamczyk2018improved, DBLP:conf/sigecom/EzraFGT20, MMN-EC24, ANN-EC26}, and varied correlation constraints~\cite{immorlica2020prophet,CaragiannisGLW21,ChekuriL21,DughmiKP24,gupta2024pairwise,LivanosP024,MaurasMR24,FeldmanMMR25}. However, traditional OCRS models operate under a strictly monotonic assumption: resources are only ever depleted. To resolve the ATP problem, our work crucially departs from this standard paradigm by introducing a novel \textit{Two-Sided OCRS} framework. In our setting, actions carry signs—accepting an action may either consume or restore available capacity—providing a powerful new rounding technique for dynamic, reversible online matching problems.

\section{Preliminaries}
\label{sec:prelim}

In this paper, we consider the following \emph{Asymmetric Trading Prophets} (\ATP) problem. A decision maker interacts with $\horizon$ sequentially arriving requests to trade a certain product. The decision maker has a capacity constraint $\atpcap \geq 1$, which means she can hold at most $\atpcap$ copies of the product at any time. Before the decision making process begins, the decision maker has $\atpinv \in [\atpcap] \cup \{0\}$ copies of the product. The decision maker can discard any number of initial copies at zero cost before the first request.  We assume without loss of generality that $\horizon \geq \atpinv$, while $\atpcap \leq \atpinv + \horizon$.

When request $t$ arrives, a price tuple $(\buyprice_t, \sellprice_t)$ is presented to the decision maker, where $(\buyprice_t, \sellprice_t)$ is independently drawn from a publicly known distribution $\atpdist_t$. The decision maker must choose exactly one action from the following three options:
\begin{itemize}
    \item Buy: if the decision maker has at most $\atpcap - 1$ copies of the product, she can buy a new copy at price $\buyprice_t$.
    \item Sell: if the decision maker has at least $1$ copy of the product, she can sell a copy at price $\sellprice_t$.
    \item Skip: the decision maker does nothing.
\end{itemize}
The goal of the decision maker is to maximize the total profit, i.e., the total selling gain minus the total buying cost. We compare an online algorithm against the offline optimum that knows the realizations of all price tuples in advance.

\paragraph{Bernoulli Distributions.}
\label{par:bernoulli-atp}
In Sections~3 and~4, we mainly focus on a Bernoulli version of the ATP problem. For every request $t \in [\horizon]$, the distribution $\atpdist_t$ has support size two: with probability $\requestprob_t$, the arriving price tuple is a non-null tuple $(\buyprice_t,\sellprice_t)$, where the parameters $\requestprob_t,\buyprice_t,\sellprice_t$ are known in advance; with probability $1-\requestprob_t$, the arriving tuple is $(+\infty,0)$, so skipping is the only useful action. In contrast to some earlier one-sided special cases, we do not assume that a non-null tuple is only a buy opportunity or only a sell opportunity: both $\buyprice_t$ and $\sellprice_t$ may be meaningful in the same request, but the decision maker can still take at most one of buy, sell, and skip. This Bernoulli case captures the main ideas behind our OCRS-based algorithms; extensions to richer finite-support request distributions require additional bookkeeping and are not part of these preliminaries.

\subsection{LP Relaxations}
\label{par:bernoulli-atp-lp}

We use the following linear-programming relaxation for Bernoulli ATP instances. The relaxation is the natural generalization of the unit-capacity relaxation from \cite{asymmetric-trading-prophets}: the variable $\matchvar_{i,j}$ represents the fractional amount of inventory acquired at time $i$ and sold at a later time $j$. We introduce an extra index $0$ for the initial inventory, and set $\buyprice_0=0$. Thus buying at index $0$ means getting one of the initial copies at zero cost, and we allow the decision maker to buyer at most $\atpinv$ copies from index $0$ (instead of $1$ for other indices).

For a feasible solution $\matchvar$, define the buy and sell marginals
\[
    \buymarg_i(\matchvar) := \sum_{j>i} \matchvar_{i,j}
    \qquad\text{for } i\in [\horizon] \cup \{0\},
    \qquad\text{and}\qquad
    \sellmarg_j(\matchvar) := \sum_{i<j} \matchvar_{i,j}
    \qquad\text{for } j\in[\horizon].
\]
We also manually define $\sellmarg_0(\matchvar)=\buymarg_{\horizon}(\matchvar)=0$. The LP is
\begin{align}
& \text{maximize}   & \sum_{i=0}^{\horizon-1}\sum_{j=i+1}^{\horizon} \matchvar_{i,j}&\cdot(\sellprice_j-\buyprice_i) && \tag{$\text{LP}_{\textsc{Relax}}$}\label{lp:prelim-bernoulli-atp} \\
& \text{subject to} & \buymarg_t(\matchvar)+\sellmarg_t(\matchvar) &~\leq~ \requestprob_t,   && \forall t\in[\horizon], \notag \\
&                   & \buymarg_0(\matchvar)           &~\leq~ \atpinv,  && \notag \\
&                   & \sum_{i<t}\sum_{j\geq t}\matchvar_{i,j} &~\leq~ \atpcap, && \forall t\in[\horizon], \notag \\
&                   & \matchvar_{i,j}            &~\geq~ 0,   && \forall 0\leq i<j\leq\horizon. \notag
\end{align}
The first constraint says that, when a real request $t$ arrives, the total probability of using it as a buy endpoint or as a sell endpoint is at most the probability $\requestprob_t$ that the request is non-null. The second constraint says that the LP cannot use more than the $\atpinv$ initial copies. The third constraint is the capacity constraint across every boundary immediately before a request: the fractional amount acquired before $t$ and sold at or after $t$ is at most the capacity $\atpcap$.

We write $\lp(\matchvar)$ for the objective value of $\matchvar$. By the definitions of $\buymarg(\cdot)$ and $\sellmarg(\cdot)$, the objective can equivalently be written as
\begin{gather}
  \lp(\matchvar)
  = \sum_{t=1}^{\horizon} \sellmarg_t(\matchvar)\cdot \sellprice_t
  - \sum_{t=1}^{\horizon} \buymarg_t(\matchvar)\cdot \buyprice_t,
\end{gather}
where the cost of the initial copies is omitted because $\buyprice_0=0$. We also define the \emph{fractional inventory path} induced by $\matchvar$ as
\begin{gather}
  \atpfracinv_t(\matchvar) := \buymarg_0(\matchvar)+\sum_{\tau=1}^t\big(\buymarg_\tau(\matchvar)-\sellmarg_\tau(\matchvar)\big),
  \qquad t=0,1,\ldots,\horizon.
\end{gather}
Equivalently, for $t<\horizon$,
\begin{gather}
  \atpfracinv_t(\matchvar)=\sum_{i=0}^t\sum_{j>t}\matchvar_{i,j},
\end{gather}
and $\atpfracinv_{\horizon}(\matchvar)=0$. Hence the constraints of \eqref{lp:prelim-bernoulli-atp} imply $\atpfracinv_t(\matchvar)\in[0,\atpcap]$ for every $t$, with the additional restriction $\atpfracinv_0(\matchvar)=\buymarg_0(\matchvar)\leq \atpinv$. The following lemma (proved in \Cref{sec:missing-proofs}) shows that the LP is a relaxation of the optimal value.

\begin{restatable}{Lemma}{relaxa}
\label{lem:prelim-bernoulli-atp-lp-relaxation}
For any Bernoulli ATP instance with ATP capacity $\atpcap$ and ATP initial inventory $\atpinv$, the optimum value of \eqref{lp:prelim-bernoulli-atp} is at least the expected profit of the optimal offline algorithm.
\end{restatable}

\subsection{Two-Sided Online Contention Resolution}
\label{subsec:prelim-two-sided-ocrs}

We now formally define the two-sided OCRS problem that we study in this paper. We assume that the reader is familiar with the standard (one-sided) OCRS for the $B$-uniform matroid; if not, a description can be found in \Cref{sec:one-sided}. At a high level, we are given a set $\universe = \{1, \ldots, \numactions\}$ and vector $x \in [0,1]^{\numactions}$ with $\sum_i x_i \leq B$. The elements of $\universe$ are then considered in some order chosen by the adversary. When an element $e \in \universe$ is considered, it becomes active with probability $x_e$ independently of all else; the OCRS must \emph{accept} or \emph{reject} an active element immediately on seeing it, subject to accepting at most $B$ items overall. The OCRS is called $\alpha$-selectable, if, for every input vector $x\in P_\F$ and
every element $e\in \universe$,
\[
    \pr[e\text{ is accepted}\mid e\text{ is active}]\geq \alpha.
\]

We now define a new ``two-sided'' OCRS problem for the rank-$\ocrscap$
uniform-matroid case. Fix an integer $\ocrscap$, called the \emph{capacity}
or \emph{upper bound}. A \emph{two-sided OCRS} instance for $\F$
is specified by
\begin{enumerate}[nosep,label=(\alph*)]
\item \label{item:1} an initial fractional inventory $\ocrsfracinv_0\in[0,\ocrscap]$, and
\item \label{item:2} a bias value $\netprob{i} \in [-1,1]$.
\item \label{item:3} In addition, the specification may include individual probability breakdowns
  $\incprob{i}, \decprob{i} \in [0,1]$ satisfying $\decprob{i} +
  \incprob{i} \leq 1$ and
  $\incprob{i}-\decprob{i} = \netprob{i}$.
\end{enumerate}
If the instance specifies the probability breakdowns in
part~\ref{item:3}, the OCRS is called \emph{distribution-aware}, else
it is said to be \emph{distribution-oblivious}.

\textbf{The Random Variables:} If the OCRS is
\emph{distribution-aware}, then for each $i \in \universe$, define independent
probability distributions $\ocrsdist_i$ supported on $\{-1,0,1\}$
satisfying:
\begin{gather}
  \decprob{i} =\pr_{X_{i}\sim\ocrsdist_i}[X_i=-1],
  \quad \text{and} \quad
  \incprob{i} =\pr_{X_i\sim\ocrsdist_i}[X_i=+1]. \label{eq:marginals}
\end{gather}
On the other hand, if the OCRS is \emph{distribution-oblivious}, then
the adversary is allowed to choose any
$\incprob{i} - \decprob{i} = \netprob{i}$; this defines the
distribution $\ocrsdist_i$ and random variable $X_i$ as
in~(\ref{eq:marginals}). Crucually, the $X_i$ variables are
independent of each other.

\textbf{Inventory Paths and Feasible Orderings:} Given the values of
$\ocrsfracinv_0$ and $\netprob{i}$, and an ordering $\sigma$ of the
elements in $\universe$, define the \emph{fractional inventory path} of the
problem instance as the sequence $(\ocrsfracinv_i)_{i=0}^\numactions$,
where
\[
    \ocrsfracinv_i(\sigma) := \ocrsfracinv_0+\sum_{j=1}^i\netprob{\sigma(j)},
    \qquad i=0,1,\ldots,\numactions.
\]
An ordering $\sigma$ is called \emph{feasible} if
$\ocrsfracinv_i(\sigma) \in[0,\ocrscap]$ for every $i$. (Note that the
feasibility does not depend on the $\incprob{i}, \decprob{i}$ values.)

\textbf{The Adversary's Choices:} Having fixed an OCRS instance, the
adversary picks a feasible ordering $\sigma$ (which is unknown to the
algorithm). If the OCRS is distribution-oblivious, it also chooses the
distributions $\{\ocrsdist_i\}_{i=1}^\numactions$ (again unknown to
the algorithm) and samples $X_j \sim \ocrsdist_j$. It then reveals the
random outcomes $X_j$ to the algorithm in order $\sigma$. \footnote{In
  the rest of this work we reduce notation by assuming that the order
  $\sigma$ is the identity permutation, but emphasize that (a) the
  order $\sigma$ cannot be decided by the algorithm, and moreover, (b)
  the algorithm does not make use of any additional information about
  the order $\sigma$ other than that $\sigma$ is a feasible ordering.}

\textbf{The OCRS Algorithm's Choices:} The algorithm knows $\F$ and
$P_\F$; as input, it is given $R_0$ and the $\netprob{i}$
values (and also the $\incprob{i}, \decprob{i}$ values in the
distribution-aware case).
\begin{enumerate}
\item Moreover, before the online process begins, the OCRS algorithm
  is allowed to choose its starting integer inventory
  $\ocrsrealinv_0\in\{0,1,\ldots,\ocrscap\}$; this choice may be
  randomized and may depend on the information known to the algorithm.

\item Then, at each time $i$, a random \emph{action} $X_{\sigma(i)}\sim\ocrsdist_{\sigma(i)}$
  is revealed. If $X_{\sigma(i)}=-1$, we call the action a \emph{decrement
    action}; if $X_{\sigma(i)}=+1$, we call it an \emph{increment action}; and
  if $X_{\sigma(i)}=0$, we call it \emph{inactive}. The algorithm chooses
  whether to take the revealed action. Let $Y_{\sigma(i)}\in\{0,1\}$ denote this
  decision, where $Y_{\sigma(i)}=1$ means that the action is taken. The \emph{realized
  inventory} evolves as
  \begin{gather}
    \textstyle \ocrsrealinv_i(\sigma) := \ocrsrealinv_0+\sum_{j=1}^i Y_{\sigma(j)}X_{\sigma(j)},
  \end{gather}
  and the algorithm must guarantee $\ocrsrealinv_i(\sigma)\in\{0,1,\ldots,\ocrscap\}$ for every
  $i$ on every realization.
\end{enumerate}
This definition contains the standard (one-sided) rank-$\ocrscap$ OCRS
problem as a special case by taking $\ocrsfracinv_0=\ocrscap$ and
requiring every nonzero action to be a decrement.

\textbf{Selectability.}
An algorithm for the two-sided OCRS problem is
\emph{$\alpha$-selectable} if, for every feasible instance and every
$i\in[\numactions]$,
\[
    \pr[Y_i=1\mid X_i=+1]\geq \alpha
    \qquad\text{and}\qquad
    \pr[Y_i=1\mid X_i=-1]\geq \alpha,
\]
whenever the corresponding conditioning event has positive
probability. Equivalently,
\[
    \pr[Y_i=1, X_i=+1]\geq \alpha\incprob{i}
    \qquad\text{and}\qquad
    \pr[Y_i=1, X_i=-1]\geq \alpha\decprob{i}.
\]
We say that the algorithm is \emph{exactly $\alpha$-selectable}, if
these inequalities hold with equality for both the non-zero actions
for every $i$. The inactive case $X_i=0$ has no effect on the
inventory, so the algorithm's behavior on inactive actions is
irrelevant for the guarantees we use.

In the following sections, we will give an exactly $\alpha$-selectable
distribution-oblivious two-sided OCRS for the unit-capacity case for
$\alpha = \nf13$, and an $\alpha$-selectable distribution-aware
two-sided OCRS for the large-capacity case with $\alpha = 1 -
o_B(1)$. Our applications to \ATP will not require the full power of
the above definition: e.g., we could have allowed our algorithms to
know the ordering $\sigma$ (but not to choose it), and to always be
distribution-aware. However, we have presented the general model above, since it seems to be of independent interest.

\section{The Unit Capacity Setting}
\label{sec:unit-capacity}

In this section, we will present an exactly
$\nicefrac{1}{3}$-selectable OCRS for the unit capacity case, i.e., for
the setting where $\ocrscap = 1$. We then show how this OCRS implies
a $\nf13$-competitive algorithm for the Bernoulli version of the unit
capacity asymmetric trading prophet problem introduced in
\S\ref{par:bernoulli-atp}. This version serves as a useful testbed, and
our solution showcases most of the ideas required for the general case.

\subsection{The Two-Sided OCRS}
\label{sec:two-sided-ocrs-unit-cap}

\begin{Theorem}
  \label{thm:unit-ocrs}
  There exists an exactly $\nf13$-selectable two-sided
  OCRS algorithm for the setting of unit capacities, i.e., with the capacity upper bound
  $\ocrscap = 1$. The algorithm applies to the more restricted \emph{distribution-oblivious} setting.
\end{Theorem}

Recall that for a two-sided OCRS instance, each index $i$ has an associated
distribution $\ocrsdist_i$ over $\{-1,0,+1\}$, and we defined
\[
  \decprob{i} := \pr_{X_i\sim\ocrsdist_i}[X_i=-1],
  \qquad
  \incprob{i} := \pr_{X_i\sim\ocrsdist_i}[X_i=+1],
  \qquad
  \netprob{i} := \incprob{i} - \decprob{i} .
\]
We recall that for simplicity of the notation, the arriving order $\sigma$ is fixed as the identity permutation. Then, the input defines target inventory levels
\[
  \textstyle \ocrsfracinv_i = \ocrsfracinv_0 + \sum_{j\le i}\netprob{j},
\]
such that $\ocrsfracinv_i \in [0, \ocrscap]$ for every $i \in [\numactions] \cup \{0\}$, while we focus on the case with $\ocrscap = 1$ in this section.

With the above notations, we show that \Cref{alg:unit-ocrs} is the desired algorithm for \Cref{thm:unit-ocrs}.

\begin{algorithm}[tbh]
  \caption{\textsc{$\nf13$-Selectable Unit Capacity OCRS}}
  \label{alg:unit-ocrs}
  \KwIn{Capacity $\ocrscap = 1$ and initial fractional inventory $\ocrsfracinv_0$.}
  Define $\ocrscompfracinv_0 ~:=~ \nicefrac{1}{3}\;(1 + \ocrsfracinv_0)$.\;
  Set initial inventory $\unitinv_0 \gets 1$ with probability
    $\ocrscompfracinv_0$, and $\unitinv_0 \gets 0$ otherwise.\;
  \For{$i = 1, \ldots, \numactions$}{
    Reveal $\delta_i$. Set $\ocrsfracinv_i = \ocrsfracinv_{i-1} + \netprob{i}$ and define $\ocrscompfracinv_i ~:=~ \nicefrac{1}{3}\;(1 + \ocrsfracinv_i)$.\;
    Set $S_i\gets 0$.\;
    Observe the random action $X_i\sim\ocrsdist_i$.\;
    \uIf(\Comment*[f]{action $i$ is a decrement action}){$X_i=-1$}{
      \If{$\unitinv_{i-1} = 1$}{
        set $S_i = 1$ w.p.\ $p^-(i) := \frac{\nf13}{\ocrscompfracinv_{i - 1}}$.\;
      }
    }
    \ElseIf(\Comment*[f]{action $i$ is an increment action}){$X_i=+1$}{
      \If{$\unitinv_{i-1} = 0$}{
        set $S_i = 1$ w.p.\ $p^+(i) := \frac{\nf13}{1 - \ocrscompfracinv_{i - 1}}$.\;
      }
    }
    $\unitinv_i \gets \unitinv_{i-1} + S_i X_i$.\;
  }
\end{algorithm}

The core idea of \Cref{thm:unit-ocrs} is to define ``conservative'' version of these targets, by moving them
away from the boundaries (which we think of as ``dangerous''), by
defining
\[
  \ocrscompfracinv_i = \nicefrac{1}{3}\;(1 + \ocrsfracinv_i).
\]
This moves values in $[0,1]$ to be between $[\nf13,\nf23]$. Now, at
time $i$, when we see a decrement action, we select it with a certain
probability $p^-(i)$; similarly, an increment action is selected with
probability $p^+(i)$. These probabilities are chosen so that (a) we
keep inventory levels faithful to the conservative targets
$\ocrscompfracinv_i$, and (b) we also select each nonzero action with
reasonable probability.

\begin{Lemma}[Well-Defined]
\label{lma:unit-ocrs-feasible}
  Both probability values $p^-(i), p^+(i)$ defined in \Cref{alg:unit-ocrs} lie in $[0,1]$, when they
  are defined.
\end{Lemma}

\begin{proof}
  Since the instance is feasible and $\ocrscap=1$, we have
  $\ocrsfracinv_i\in[0,1]$ for every $i$. Hence
  $\ocrscompfracinv_i\in[\nf13,\nf23]$ for every $i$. Therefore
  \[
    p^-(i)=\frac{\nf13}{\ocrscompfracinv_{i-1}}\in[0,1]
    \qquad\text{and}\qquad
    p^+(i)=\frac{\nf13}{1-\ocrscompfracinv_{i-1}}\in[0,1],
  \]
  whenever the corresponding action is observed.
\end{proof}

The next lemma shows the main intuition behind the algorithm: that we
can maintain a precise control over the distribution of the inventory
level after each step.
\begin{Lemma}[Invariant]
\label{lma:unit-ocrs-inv-distribution}
  The inventory level after timestep $i$ is $1$ with probability
  exactly  $\ocrscompfracinv_i$; i.e., \[ \pr[\unitinv_i = 1] = \ocrscompfracinv_i.\]
\end{Lemma}

\begin{proof}
  We prove this claim by induction. The base case of the process is
  step $0$ (initialization), where \Cref{alg:unit-ocrs} sets $\unitinv_0 = 1$
  with probability exactly $\ocrscompfracinv_0$. For the inductive step,
  assume that $\pr[\unitinv_{i-1}=1]=\ocrscompfracinv_{i-1}$. Since $X_i$ is
  sampled independently of the past, the probability that the decrement
  action is taken at step $i$ is
  \[
    \pr[\unitinv_{i-1}=1]\cdot \pr[X_i=-1]\cdot p^-(i)
    = \ocrscompfracinv_{i-1}\cdot \decprob{i}\cdot
      \frac{\nf13}{\ocrscompfracinv_{i-1}}
    = \nf13\cdot \decprob{i} .
  \]
  Similarly, the probability that the increment action is taken at
  step $i$ is
  \[
    \pr[\unitinv_{i-1}=0]\cdot \pr[X_i=+1]\cdot p^+(i)
    = (1-\ocrscompfracinv_{i-1})\cdot \incprob{i}\cdot
      \frac{\nf13}{1-\ocrscompfracinv_{i-1}}
    = \nf13\cdot \incprob{i} .
  \]
  Therefore,
  \[
    \pr[\unitinv_i=1]
    = \ocrscompfracinv_{i-1}+\nf13\cdot\incprob{i}-\nf13\cdot\decprob{i}
    = \ocrscompfracinv_{i-1}+\nf13\cdot\netprob{i}
    = \ocrscompfracinv_i,
  \]
  as desired.
\end{proof}

Combining \Cref{lma:unit-ocrs-feasible} and \Cref{lma:unit-ocrs-inv-distribution} together proves \Cref{thm:unit-ocrs}.

\begin{proof}[Proof of \Cref{thm:unit-ocrs}]
  \Cref{lma:unit-ocrs-feasible} guarantees that \Cref{alg:unit-ocrs} is well-defined. It remains to show the probability of $S_i = 1$ is exactly $\nf13$ when $X_i$ is either $+1$ or $-1$.

  Consider any index $i$.
  By \Cref{lma:unit-ocrs-inv-distribution} and the independence between $\unitinv_{i-1}$ and $X_i$,
  the decrement action is taken with probability
  \[
    \pr[\unitinv_{i-1}=1]\cdot\pr[X_i=-1]\cdot p^-(i)
    = \ocrscompfracinv_{i-1}\cdot\decprob{i}\cdot
      \frac{\nf13}{\ocrscompfracinv_{i-1}}
    = \nf13\cdot\decprob{i} .
  \]
  Similarly, the increment action is taken with probability
  \[
    \pr[\unitinv_{i-1}=0]\cdot\pr[X_i=+1]\cdot p^+(i)
    = (1-\ocrscompfracinv_{i-1})\cdot\incprob{i}\cdot
      \frac{\nf13}{1-\ocrscompfracinv_{i-1}}
    = \nf13\cdot\incprob{i} .
  \]
  Equivalently, conditional on either nonzero action being realized,
  the action is accepted with probability exactly $\nf13$. Therefore,
  \Cref{alg:unit-ocrs} is an exactly $\nicefrac{1}{3}\,$-selectable
  OCRS.
\end{proof}

Observe that the OCRS is not only distribution-oblivious but also
``just-in-time'': it does not need the information about the
$\netprob{i}$ values in advancem and it uses $\netprob{i}$ when
deciding about element $i$.

\subsection{\texorpdfstring{A $\nicefrac{1}{3}\,$-Competitive Algorithm for Trading Prophet}{A 1/3-Competitive Algorithm for Trading Prophet}}
\label{subsec:unit-atp-via-ocrs}

Now, we show how the exact selectability guarantee from
\Cref{thm:unit-ocrs} can be used as a black-box rounding tool for the
unit-capacity asymmetric trading prophet problem. We focus on the
Bernoulli ATP instances described in \S\ref{par:bernoulli-atp}. In
\Cref{sec:atp-general}, we will show how to extend the high-level ideas of the
two-sided OCRS algorithm to the general unit-capacity asymmetric
trading prophet problem with non-Bernoulli agents. Throughout this
subsection, we specialize the LP relaxation from
\S\ref{par:bernoulli-atp-lp} to the unit-capacity case $\atpcap=\atpinv=1$.

We next state the reduction in a slightly more general form: exact
$\alpha$-selectability immediately gives an $\alpha$-approximation.
The exactness is important because buy actions have a negative
contribution to the objective; the argument needs buys and sells to be
scaled by the same factor.

\begin{Theorem}
  \label{thm:exact-alpha-ocrs-to-one-sided-atp}
  Suppose every feasible unit-capacity two-sided OCRS instance admits
  an exactly $\alpha$-selectable online contention resolution scheme.
  Then the Bernoulli unit-capacity ATP problem admits an online
  algorithm whose expected profit is at least $\alpha$ times the
  optimal value of \eqref{lp:prelim-bernoulli-atp} with $\atpcap=\atpinv=1$.
  Consequently, the algorithm is an $\alpha$-approximation to the
  expected offline optimum.
\end{Theorem}

\begin{proof}
  Let $x^*$ be an optimal solution to \eqref{lp:prelim-bernoulli-atp}
  with $\atpcap=\atpinv=1$. For simplicity, in this proof, we rewrite
  $\buymarg_t=\buymarg_t(x^*)$ and
  $\sellmarg_t=\sellmarg_t(x^*)$.

  We first construct a virtual two-sided OCRS instance and then
  simulate its random actions using the real arrivals. The virtual
  OCRS instance has initial fractional inventory
  $\ocrsfracinv_0=\buymarg_0$. For every real request $t\in[\horizon]$, define a
  distribution $\ocrsdist_t$ over $\{-1,0,+1\}$ by
  \[
    \pr_{X_t\sim\ocrsdist_t}[X_t=-1]=\sellmarg_t,
    \qquad
    \pr_{X_t\sim\ocrsdist_t}[X_t=+1]=\buymarg_t,
  \]
  and $\pr[X_t=0]=1-\sellmarg_t-\buymarg_t$. These probabilities are
  well-defined because the LP constraint gives
  $\buymarg_t+\sellmarg_t\le \requestprob_t\le1$. After the virtual actions
  corresponding to requests $1,\ldots,t$, the fractional inventory is
  \begin{equation}
    \label{eq:ocrs-fractional-path-from-lp}
    \ocrsfracinv_t
    := \buymarg_0 + \sum_{\tau=1}^t
       \big(\buymarg_\tau-\sellmarg_\tau\big)
    = \sum_{i=0}^{t}
      \sum_{j>t} x^*_{i,j} .
  \end{equation}
  The equality follows by canceling all trades whose buy and sell
  endpoints both occur at or before $t$, and all trades whose buy
  endpoint lies after $t$. The right-hand side of
  \eqref{eq:ocrs-fractional-path-from-lp} is nonnegative, since the variables take on non-negative values. It is also at
  most one for $t<\horizon$, by the capacity constraint of
  \eqref{lp:prelim-bernoulli-atp} applied to boundary $t+1$, and it
  equals zero for $t=\horizon$. Hence the virtual OCRS instance is feasible.

  We now explain how to simulate the virtual action $X_t$ online. When a non-null tuple arrives at
  time $t$ (with probability $\requestprob_t$), we independently set $X_t=-1$ with probability
  $\sellmarg_t/\requestprob_t$, set $X_t=+1$ with probability $\buymarg_t/\requestprob_t$,
  and set $X_t=0$ otherwise. If a null tuple arrives, we set
  $X_t=0$. This gives exactly the distribution $\ocrsdist_t$, and the
  random actions remain independent across requests.

  The trading algorithm runs the exactly $\alpha$-selectable OCRS on
  the virtual instance. The OCRS chooses its initial integer inventory
  in $\{0,1\}$; the trading algorithm implements this choice by
  keeping the initial copy if the OCRS starts with inventory $1$, and
  disposing of it at zero revenue otherwise. If the OCRS accepts a
  decrement action $X_t=-1$, the algorithm sells at revenue $\sellprice_t$; if
  it accepts an increment action $X_t=+1$, the algorithm buys at cost
  $\buyprice_t$. The feasibility of the OCRS ensures that the realized
  inventory always remains in $\{0,1\}$, so every accepted virtual
  action can be implemented as a feasible trading action.

  By exact $\alpha$-selectability, every real sell at time $t$ is
  performed with probability exactly $\alpha\sellmarg_t$, and every
  real buy at time $t$ is performed with probability exactly
  $\alpha\buymarg_t$. Thus the expected profit of the algorithm is
  \[
    \sum_{t=1}^{\horizon} \sellprice_t\cdot \alpha\sellmarg_t
    -
    \sum_{t=1}^{\horizon} \buyprice_t\cdot \alpha\buymarg_t
    = \alpha\cdot \lp(x^*),
  \]
  where the equality uses the marginal form of the LP objective from
  \S\ref{par:bernoulli-atp-lp}. Since
  \eqref{lp:prelim-bernoulli-atp} is a relaxation of the offline
  optimum by \Cref{lem:prelim-bernoulli-atp-lp-relaxation}, the theorem follows.
\end{proof}

Combining \Cref{thm:exact-alpha-ocrs-to-one-sided-atp} and
\Cref{thm:unit-ocrs} immediately gives the following
\Cref{cor:one-sided-unit-atp-one-third}.

\begin{Corollary}
  \label{cor:one-sided-unit-atp-one-third}
  For the Bernoulli unit-capacity ATP problem, there exists an online
  algorithm with expected profit at least
  $\nicefrac{1}{3} \cdot \E[\opt]$, where $\opt$ denotes the profit of
  the optimal offline algorithm.
\end{Corollary}

\section{Large Capacity Two-Sided OCRS and Trading Prophets}
\label{sec:large-capacity-ocrs-and-atp}

In this section, we present a $1-O(\sqrt{\log \ocrscap/\ocrscap})$-selectable OCRS for the large capacity case. We note that although the OCRS algorithm we present is not an \emph{exactly} $1-O(\sqrt{\log \ocrscap/\ocrscap})$-selectable OCRS, and therefore does not give a $1+O(\sqrt{\log \atpinv/\atpinv})$ approximation algorithm for the large capacity asymmetric trading prophet problem via a black-box reduction, a $1+O(\sqrt{\log \atpinv/\atpinv})$ approximation is still achievable by applying an extra ``stack-style coupling'' idea to the solution of the LP relaxation.

\subsection{\texorpdfstring{A $1-O(\sqrt{\log \ocrscap/\ocrscap})$-selectable OCRS}{A 1-O(sqrt(log B/B))-selectable OCRS}}
\label{subsec:large-ocrs}

\begin{Theorem}
\label{thm:large-ocrs}
There exists a $1-O(\sqrt{\log \ocrscap/\ocrscap})$-selectable OCRS algorithm for the two-sided OCRS problem with capacity upper bound $\ocrscap$. The algorithm only works for the \emph{distribution-aware} setting.
\end{Theorem}

Before proving \Cref{thm:large-ocrs}, we first present a high-level intuition of our proof. Throughout this subsection, fix a feasible two-sided OCRS instance with capacity upper bound $\ocrscap$. We assume $\ocrscap$ is sufficiently large, as otherwise \Cref{thm:large-ocrs} must hold. The instance is specified by an initial fractional inventory $\ocrsfracinv_0\in[0,\ocrscap]$ and distributions $\ocrsdist_1,\ldots,\ocrsdist_\numactions$ over $\{-1,0,+1\}$. For each $i$, recall that we defined
\[
    \decprob{i}:=\pr_{X_i\sim\ocrsdist_i}[X_i=-1],
    \qquad
    \incprob{i}:=\pr_{X_i\sim\ocrsdist_i}[X_i=+1],
    \qquad
    \netprob{i}:=\incprob{i}-\decprob{i} .
\]
Recall that the arriving order $\sigma$ is fixed as the identity distribution. Then, the fractional inventory path is
\[
    \ocrsfracinv_i=\ocrsfracinv_0+\sum_{j=1}^i\netprob{j}\in[0,\ocrscap]
    \quad\text{for every } i=0,1,\ldots,\numactions .
\]
We also define
\[
    \eps := \sqrt{\frac{\log \ocrscap}{\ocrscap}},
    \qquad
    \ocrscompressfactor := 1-2\eps,
    \qquad
    \ocrswindow := \eps\cdot\ocrscap .
\]
The parameter $\ocrscompressfactor$ is the compression factor of the fractional inventory path, and $\ocrswindow$ is the buffer left on each side of the capacity interval. Define the compressed fractional inventory path
\[
    \ocrscompfracinv_i := \ocrscompressfactor\cdot \ocrsfracinv_i + \ocrswindow .
\]
By the definitions of $\ocrscompressfactor$ and $\ocrswindow$, we have $\ocrscompfracinv_i \in [\ocrswindow,\ocrscap-\ocrswindow]$ for every $i$,
i.e., we map each inventory $\ocrsfracinv_i$ from $[0, \ocrscap]$ to $[\ocrswindow, \ocrscap - \ocrswindow]$ to get the compressed fractional inventory $\ocrscompfracinv_i$.

Now, we introduce the core idea for proving \Cref{thm:large-ocrs}. Similar to the unit-capacity OCRS algorithm, we define a targeted inventory distribution for each $i \in [\numactions]$, and the OCRS algorithm follows the pre-determined distributions to decide the probability of taking an action. The targeted distribution we set for action $i$ is a discrete Laplace distribution centered at the compressed fractional inventory position $\ocrscompfracinv_i$. To introduce the discrete Laplace distribution, we first define a base distribution $\ocrsbasedist$ as follows:
\[
    \ocrsbasedist(z) := \frac{1-\ocrscompressfactor^{1/3}}{1+\ocrscompressfactor^{1/3}}\cdot\left(\ocrscompressfactor^{1/3}\right)^{|z|},
    \qquad z\in\mathbb Z .
\]

If the center $\ocrscompfracinv_i$ for action $i$ is an integer, our targeted distribution for $i$ simply becomes $\ocrsbasedist(\largeinv - \ocrscompfracinv_i)$. However, the value of $\ocrscompfracinv_i$ may not be an integer in general. To fix this issue, for a center $c\in\mathbb R$, we define $m(c)=\lfloor c\rfloor$ and $r(c)=c-m(c)$, and let $\ocrsrawdist_c(\largeinv)$ be the linearly interpolated discrete Laplace distribution centered at $c$:
\[
    \ocrsrawdist_c(\largeinv)
    := (1-r(c))\ocrsbasedist(\largeinv-m(c)) + r(c)\ocrsbasedist(\largeinv-m(c)-1),
    \qquad \largeinv\in\mathbb Z .
\]
Equivalently, $\ocrsrawdist_c$ is a convex combination of the distributions $m(c)+Z$ and $m(c)+1+Z$, where $Z\sim\ocrsbasedist$; hence its mean is exactly $c$.

Our final step to settle the targeted distribution for $i$ is to note that the support of a targeted distribution must fall in $\{0,1,\ldots,\ocrscap\}$, as at any moment of the OCRS algorithm we design, the inventory level must remain between $[0, \ocrscap]$. However, the current definition of distribution $\ocrsrawdist_c(\largeinv)$ may contain probability mass outside of $\{0,1,\ldots,\ocrscap\}$.  To fix this issue, for any center $c$, we further define $\ocrstargetdist_c$ to be the distribution obtained by truncating $\ocrsrawdist_c$ to the feasible inventory set $\{0,1,\ldots,\ocrscap\}$ by moving all mass below $0$ to $0$, and all mass above $\ocrscap$ to $\ocrscap$. Formally,
\[
\ocrstargetdist_c(\largeinv) :=
\begin{cases}
    \sum_{h\leq 0}\ocrsrawdist_c(h), & \largeinv=0,\\
    \ocrsrawdist_c(\largeinv), & 1\leq \largeinv\leq \ocrscap-1,\\
    \sum_{h\geq \ocrscap}\ocrsrawdist_c(h), & \largeinv=\ocrscap.
\end{cases}
\]
Let $\ocrstargetcdf_c(\largeinv):=\sum_{h=0}^{\largeinv} \ocrstargetdist_c(h)$ be the CDF of $\ocrstargetdist_c$, with the convention $\ocrstargetcdf_c(\largeinv)=0$ for $\largeinv<0$ and $\ocrstargetcdf_c(\largeinv)=1$ for $\largeinv\geq \ocrscap$.  We also define
\[
    \ocrstargetmean(c)~:=~\sum_{\largeinv=0}^{\ocrscap} \largeinv\cdot \ocrstargetdist_c(\largeinv)
\]
to be the mean of the truncated distribution centered at $c$. For each  $i \in [\numactions]$, we define
\begin{align}
     \ocrsrawdist_i := \ocrsrawdist_{\ocrscompfracinv_i},
    \qquad
    \ocrstargetdist_i := \ocrstargetdist_{\ocrscompfracinv_i},
    \qquad
    \ocrstargetcdf_i := \ocrstargetcdf_{\ocrscompfracinv_i} . \label{eq:large-capacity-target-dist}
\end{align}
Then, $\ocrstargetdist_i$ is the targeted distribution we construct for $i$.

Finally, to simplify our analysis, we also define the intermediate center obtained after accounting for the decrement part of the action but before accounting for the increment part:
\[
    \ocrscompfracinv_i^-:=\ocrscompfracinv_{i-1}-\ocrscompressfactor\cdot\decprob{i} .
\]
Then, we have $\ocrscompfracinv_i=\ocrscompfracinv_i^-+\ocrscompressfactor\cdot\incprob{i}$.  We also define
\begin{align}
    \ocrstargetdist_{i^-} := \ocrstargetdist_{\ocrscompfracinv^-_i},
    \qquad
    \ocrstargetcdf_{i^-} := \ocrstargetcdf_{\ocrscompfracinv^-_i} . \label{eq:large-capacity-target-dist-2}
\end{align}

With these notations, we show that \Cref{alg:large-ocrs} is the desired algorithm for \Cref{thm:large-ocrs}.

\begin{algorithm}[tbh]
\caption{\textsc{Large Capacity OCRS}}
\label{alg:large-ocrs}
\KwIn{Capacity $\ocrscap$ and initial fractional inventory $\ocrsfracinv_0$.}
Define distribution $\ocrstargetdist_0$ via \eqref{eq:large-capacity-target-dist}, and sample the initial inventory $\largeinv_0$ from $\ocrstargetdist_0$.\;
\For{$i = 1,\ldots,\numactions$}{
    Reveal $\decprob{i}$ and $\incprob{i}$. Set $\netprob{i} = \incprob{i} - \decprob{i}$ and update $\ocrsfracinv_i = \ocrsfracinv_{i-1} + \netprob{i}$.\;
    Define distribution $\ocrstargetdist_i$ via \eqref{eq:large-capacity-target-dist} and $\ocrstargetdist_{i^-}$ via \eqref{eq:large-capacity-target-dist-2}.\;
    Observe the random action $X_i\sim\ocrsdist_i$. If $X_i=0$, \textbf{continue}.\;
    \If{$X_i=-1$}{
        If the current inventory level is $\largeinv \geq 1$, accept the action with probability
        \begin{gather}
            p^-(i,\largeinv):=\frac{\ocrstargetcdf_{i^-}(\largeinv-1)-\ocrstargetcdf_{i-1}(\largeinv-1)}{\decprob{i}\cdot \ocrstargetdist_{i-1}(\largeinv)}.
        \end{gather}\endgraf
    }
    \If{$X_i=+1$}{
        If the current inventory level is $\largeinv\leq \ocrscap-1$, accept the action with probability
        \begin{gather}
            p^+(i,\largeinv):=\frac{\ocrstargetcdf_{i^-}(\largeinv)-\ocrstargetcdf_i(\largeinv)}{\incprob{i}\cdot \ocrstargetdist_{i-1}(\largeinv)}.
        \end{gather}\endgraf
    }
}
\end{algorithm}

To begin our proof, we first provide the following \Cref{clm:large-ocrs-cdf-bound}, which are some facts about the distribution $\ocrstargetdist_c$ we define.

\begin{restatable}{Claim}{cdf}
\label{clm:large-ocrs-cdf-bound}
Let $c\in[\ocrswindow-1,\ocrscap-\ocrswindow+1]$ and $0\leq d\leq \ocrscompressfactor$. Let $\ocrstargetcdf_c$ and $\ocrstargetdist_c$ denote the CDF and the truncated distribution obtained from the center $c$. Then:
\begin{align*}
    0\leq \ocrstargetcdf_{c-d}(\largeinv-1)-\ocrstargetcdf_c(\largeinv-1)
    &\leq \frac{d}{\ocrscompressfactor^{1/3}}\cdot \ocrstargetdist_c(\largeinv)
    &&\forall \largeinv=1,\ldots,\ocrscap,\\
    0\leq \ocrstargetcdf_c(\largeinv)-\ocrstargetcdf_{c+d}(\largeinv)
    &\leq \frac{d}{\ocrscompressfactor^{1/3}}\cdot \ocrstargetdist_c(\largeinv)
    &&\forall \largeinv=0,\ldots,\ocrscap-1.
\end{align*}
Moreover, if $|c-c'|\leq \ocrscompressfactor$, then we have
\[
    \ocrstargetdist_{c'}(\largeinv)\leq \ocrscompressfactor^{-2/3}\cdot\ocrstargetdist_c(\largeinv)
    \qquad\text{for every }\largeinv=0,1,\ldots,\ocrscap .
\]
\end{restatable}

We defer the proof of \Cref{clm:large-ocrs-cdf-bound} to \Cref{sec:large-capacity-missing}, and first show via \Cref{clm:large-ocrs-cdf-bound} that  the probabilities used in \Cref{alg:large-ocrs} are valid.

\begin{Lemma}
\label{lma:large-ocrs-feasible}
\Cref{alg:large-ocrs} is well-defined, i.e., the probabilities $p^-(i,\largeinv)$ and $p^+(i,\largeinv)$ both lie between $[0, 1]$.
\end{Lemma}

\begin{proof}
We first show that $p^-(i,\largeinv) \in [0, 1]$. Since $\ocrscompfracinv_i^- = \ocrscompfracinv_{i-1}-\ocrscompressfactor\cdot\decprob{i}$, applying \Cref{clm:large-ocrs-cdf-bound} with $c=\ocrscompfracinv_{i-1}$ and $d=\ocrscompressfactor\cdot\decprob{i}$ gives
\[
    0\leq \ocrstargetcdf_{i^-}(\largeinv-1)-\ocrstargetcdf_{i-1}(\largeinv-1)
    \leq \ocrscompressfactor^{2/3}\cdot\decprob{i}\cdot\ocrstargetdist_{i-1}(\largeinv)
    \leq \decprob{i}\cdot\ocrstargetdist_{i-1}(\largeinv),
\]
which implies $p^-(i,\largeinv)\in[0,1]$ .

Now consider the increment case. Since $\ocrscompfracinv_i = \ocrscompfracinv_i^- + \ocrscompressfactor\cdot\incprob{i}$,
applying \Cref{clm:large-ocrs-cdf-bound}  with $c = \ocrscompfracinv_i^-$ and $d=\ocrscompressfactor\cdot\incprob{i}$ gives
\[
    0\leq \ocrstargetcdf_{i^-}(\largeinv)-\ocrstargetcdf_i(\largeinv)
    \leq \ocrscompressfactor^{2/3}\cdot\incprob{i}\cdot\ocrstargetdist_{i^-}(\largeinv).
\]
Since $|\ocrscompfracinv_i^- - \ocrscompfracinv_{i-1}|\leq \ocrscompressfactor$, the final part of \Cref{clm:large-ocrs-cdf-bound} implies
$\ocrstargetdist_{i^-}(\largeinv)\leq\ocrscompressfactor^{-2/3}\cdot\ocrstargetdist_{i-1}(\largeinv)$. Hence the numerator is at most $\incprob{i}\cdot\ocrstargetdist_{i-1}(\largeinv)$, and $p^+(i,\largeinv)\in[0,1]$ whenever it is used.
\end{proof}

After proving that \Cref{alg:large-ocrs} is well-defined, we next show that it indeed follows the pre-determined inventory distributions. This is the same guiding principle as in the unit-capacity OCRS: the transition probabilities are chosen so that the inventory distribution after each step becomes the next target distribution. To be specific, we prove the following:

\begin{Lemma}
\label{lma:large-ocrs-inv-distribution}
In \Cref{alg:large-ocrs}, the inventory distribution after every step $i \in [n] \cup \{0\}$ (where $i = 0$ represents the initial inventory distribution) is
 exactly $\ocrstargetdist_i$.
\end{Lemma}

\begin{proof}
We prove the distributional invariant by induction. The base case is true by the initialization of the algorithm. Now assume the inventory distribution after step $i-1$ is $\ocrstargetdist_{i-1}$. For every $\largeinv=0,1,\ldots,\ocrscap-1$, the CDF after step $i$ satisfies
\begin{align*}
\Pr{\largeinv_i\leq \largeinv}
&=\ocrstargetcdf_{i-1}(\largeinv)
  +\decprob{i}\cdot\ocrstargetdist_{i-1}(\largeinv+1)\cdot p^-(i,\largeinv+1)
  -\incprob{i}\cdot\ocrstargetdist_{i-1}(\largeinv)\cdot p^+(i,\largeinv)\\
&=\ocrstargetcdf_{i-1}(\largeinv)
  +\big(\ocrstargetcdf_{i^-}(\largeinv)-\ocrstargetcdf_{i-1}(\largeinv)\big)
  -\big(\ocrstargetcdf_{i^-}(\largeinv)-\ocrstargetcdf_i(\largeinv)\big)\\
&=\ocrstargetcdf_i(\largeinv).
\end{align*}
Therefore, the inventory distribution after step $i$ is exactly $\ocrstargetdist_i$.
\end{proof}

It remains to show that following these distributions gives a high enough probability of taking each nonzero action. To prove this argument, we first introduce the following \Cref{clm:large-ocrs-mean-slope}, which states that if we view the expectation $\ocrstargetmean(c)$ of truncated distribution $\ocrstargetdist_{c}$ as a function of center $c$, the function $\ocrstargetmean(c)$ satisfies a lower Lipschitzness property:

\begin{restatable}{Claim}{slope}
\label{clm:large-ocrs-mean-slope}
For every $c,c'\in[\ocrswindow-1,\ocrscap-\ocrswindow+1]$ that satisfies $c<c'$, we have
\[
    \ocrstargetmean(c')-\ocrstargetmean(c)\geq (1-\eps)\cdot(c'-c).
\]
\end{restatable}

We defer the proof of \Cref{clm:large-ocrs-mean-slope} to \Cref{sec:large-capacity-missing}, and first use \Cref{clm:large-ocrs-mean-slope} to complete the proof of \Cref{thm:large-ocrs}.

\begin{proof}[Proof of \Cref{thm:large-ocrs}]
\Cref{lma:large-ocrs-feasible} shows that \Cref{alg:large-ocrs} is well-defined. Therefore, it remains to prove the selectability of \Cref{alg:large-ocrs}. Now, we show  that the selectability of \Cref{alg:large-ocrs} is at least $1 - 3\eps = 1 - O(\sqrt{\log \ocrscap/\ocrscap})$.

Consider an action $i$. For a decrement realization $X_i=-1$, the core observation is that with \Cref{lma:large-ocrs-inv-distribution}, the probability that the decrement action is accepted is exactly the expected decrease in inventory caused by the decrement part of step $i$:
\[
    \Pr{S_i=1 \land X_i=-1}
    =\ocrstargetmean(\ocrscompfracinv_{i-1})-\ocrstargetmean(\ocrscompfracinv_i^-).
\]
Since $\ocrscompfracinv_{i-1}-\ocrscompfracinv_i^-=\ocrscompressfactor\cdot\decprob{i}$, \Cref{clm:large-ocrs-mean-slope} gives
\[
    \Pr{S_i=1 \land X_i=-1}
    \geq (1-\eps)\cdot\ocrscompressfactor\cdot\decprob{i},
\]
which implies $\Pr{S_i = 1 ~|~ X_i = -1} \geq (1 - \eps) \cdot \ocrscompressfactor$.

Similarly, for an increment realization $X_i=+1$, the probability that the increment action is accepted is exactly the expected increase in inventory caused by the increment part of step $i$:
\[
    \Pr{S_i=1 \land X_i=+1}
    =\ocrstargetmean(\ocrscompfracinv_i)-\ocrstargetmean(\ocrscompfracinv_i^-)
    \geq (1-\eps)\cdot\ocrscompressfactor\cdot\incprob{i},
\]
and therefore $\Pr{S_i=1 ~|~ X_i=+1} \geq (1 - \eps) \cdot \lambda$.

Note that $(1-\eps)\cdot\ocrscompressfactor=(1-\eps)\cdot(1-2\eps)\ge 1-3\eps$. Therefore, \Cref{alg:large-ocrs} is $(1 - 3\eps)$-selectable. which gives the desired selectability guarantee.
\end{proof}

\subsection{Large Capacity Trading Prophets}
\label{subsec:large-atp}

In this subsection, we show how to apply the ideas from the large capacity OCRS algorithm to the Bernoulli ATP problem. Our main result is a $1+O(\sqrt{\log \atpinv/\atpinv})$ approximation for this special ATP variant. For the general case beyond Bernoulli distributions, we defer the proofs to \Cref{sec:atp-general}.

\begin{Theorem}
    \label{thm:large-atp}
    For the Bernoulli ATP problem described in \S\ref{par:bernoulli-atp} with capacity $\atpcap$ and initial inventory $\atpinv$, where $\atpcap\geq\atpinv$, there exists an online algorithm whose expected profit is at least a $1-O(\sqrt{\log \atpinv/\atpinv})$ fraction of the expected offline optimum.
\end{Theorem}

\subsubsection{Algorithm Overview}

We first give an overview of the algorithm for \Cref{thm:large-atp}. Throughout this subsection, we assume the initial inventory $\atpinv$ is sufficiently large, as otherwise \Cref{thm:large-atp} must hold.

The high-level idea is to convert the OCRS algorithm (\Cref{alg:large-ocrs}) into an algorithm for the large capacity ATP problem. However, this introduces the following two challenges:

\paragraph{Challenge 1: the absence of exactly selectable OCRS.} Our first observation is that unlike a black-box reduction provided in \Cref{subsec:unit-atp-via-ocrs}, a black-box reduction from \Cref{thm:large-ocrs} does not directly imply a $1+O(\sqrt{\log \atpinv/\atpinv})$ approximation. The main reason is that the reduction in \Cref{subsec:unit-atp-via-ocrs} crucially uses an \emph{exactly} selectable OCRS: both the probabilities of buy and sell are scaled by exactly the same factor, and hence the LP objective, which contains positive sell revenues and negative buy costs, is scaled uniformly. In contrast, \Cref{thm:large-ocrs} only gives a lower bound on the probability of accepting each action. Such a lower bound is useful for sell actions, but for buy actions we would need an upper bound on the probability of paying the buying cost.

One may question if we could sharpen the analysis of \Cref{alg:large-ocrs} to give an upper bound for the $+1$ action, which further leads to an upper bound for buy actions for the trading prophet problem. Here, the main intuition is that without truncation, both a $+1$ action and a $-1$ action would be accepted with probability exactly equal to the corresponding change in the compressed fractional inventory path, while the truncation changes this probability only by a very small tail term. However, this observation alone still does not yield a black-box approximation for ATP. Indeed, it is possible to show that for \Cref{alg:large-ocrs}, both the probabilities of $+1$ and $-1$ actions are scaled by some (possibly different) factors of $1-O(\sqrt{\log \atpinv/\atpinv})$, while the factor for the $+1$ action is at most $1/\poly(\atpinv)$ larger than the factor for the $-1$ action, as the truncated part of the distributions we constructed in \Cref{alg:large-ocrs} is at most $1/\poly(\atpinv)$. However, when applying to the ATP problem, as this imbalance can accumulate over $\horizon$ rounds, for large $\horizon$ the additional buying cost can be much larger than the target $O(\sqrt{\log \atpinv/\atpinv})$ loss.

To bypass this issue, our main idea is to apply an additional refinement to the optimal solution of the LP relaxation. After solving the LP relaxation, we rematch the fractional buys and sells using a stack. When scanning the timeline, we first pop the fractional sells of the current request from the stack, and then push the fractional buys of the same request onto the stack. Thus every infinitesimal matched layer is bought and later sold at the same fractional inventory interval: the buy moves the fractional inventory from some level $r$ to $r+\delta$, and the corresponding sell moves it back from $r+\delta$ to $r$. Since the acceptance probability in our large-capacity rounding depends only on the change of the truncated target mean over this inventory interval, the buy and sell sides of the same layer are multiplied by exactly the same probability factor. This restores the ``exact scaling'' needed for the ATP objective, but only after the LP solution is equipped with this stack-style matching.

\textbf{Challenge 2: the difference between $\atpinv$ and $\atpcap$.} After applying the above stack-style matching idea, it remains to provide an algorithm to round the refined LP solution. Our main idea is to use an OCRS-style algorithm: we define a group of truncated discrete Laplace distributions as the targeted inventory distributions after each step. Then, we implement an algorithm similar to \Cref{alg:large-ocrs} to chase these pre-determined inventory distributions.

The issue arises when we are truncating the discrete Laplace distributions. If the distributions are truncated down to $\{0,1,\ldots,\atpinv\}$, then our inventory level is never above $\atpinv$, which can be arbitrarily bad as the fractional inventory level suggested by the LP solution can go above $\atpinv$. However, if we truncate the distributions to $\{0,1,\ldots,\atpcap\}$, we might be in trouble at the very beginning: the initial inventory sampled from the distribution might go above $\atpinv$, which is invalid as $\atpinv$ represents the initial inventory upper bound.

To resolve this issue, our algorithm still truncates the inventory distributions to $\{0,1,\ldots,\atpcap\}$, while the profit gained from an initial inventory greater than $\atpinv$ is excluded when counting the algorithm's performance. We will show in the proof that the total excluded profit only contains an $O(\sqrt{\log \atpinv/\atpinv})$ fraction of the optimal LP solution, and therefore the $1+O(\sqrt{\log \atpinv/\atpinv})$ approximation still holds.

\subsubsection{Stack Rematching}

To prove \Cref{thm:large-atp}, we start from introducing more details about the above stack-style matching idea. We begin with defining some notations we need to use. Let $\prelpsol$ be an optimal solution to the LP relaxation \eqref{lp:prelim-bernoulli-atp}. For any feasible solution $x$, we define
\begin{equation}
\label{eq:large-atp-fractional-paths}
    \atpfracinv_0(x):=\buymarg_0(x),
    \quad
    \atpfracinv_t^-(x):=\atpfracinv_{t-1}(x)-\sellmarg_t(x)
    \quad \text{and} \quad
    \atpfracinv_t(x):=\atpfracinv_t^-(x)+\buymarg_t(x)
    \quad\text{for }t\in [\horizon]
\end{equation}
to be the fractional inventories suggested by the solution $x$. Then, we have
\[
    \atpfracinv_t(x)=\buymarg_0(x)+\sum_{\tau=1}^t\big(\buymarg_\tau(x)-\sellmarg_\tau(x)\big).
\]
By the constraints from \eqref{lp:prelim-bernoulli-atp}, there must be $\atpfracinv_t(x),\atpfracinv_t^-(x)\in[0,\atpcap]$ for every $t$, and $\atpfracinv_0(x)\leq\atpinv$, and $\atpfracinv_\horizon(x)=0$.

We will show that \Cref{alg:stack-rematching} is the algorithm that generates a refined solution $x^*$ using the above stack-style matching idea.

\begin{algorithm}[tbh]
\caption{\textsc{Stack Rematching of an LP Solution}}
\label{alg:stack-rematching}
\KwIn{Optimal solution $\{\prelpsol_{i,j}\}_{0 \leq i < j \leq \horizon}$ of \eqref{lp:prelim-bernoulli-atp}.}
Initialize $x^*_{i,j}=0$ for all $0\leq i<j\leq\horizon$.\;
Initialize an empty stack $\stack$.\;
If $\buymarg_0(\prelpsol)>0$, push the block $(0,0,\buymarg_0(\prelpsol))$ onto $\stack$, where the three coordinates are the buy index, the lower endpoint, and the upper endpoint of the occupied inventory interval.\;
\For{$t=1,\ldots,\horizon$}{
    Set $\remmass\leftarrow \sellmarg_t(\prelpsol)$.\;
    \While{$\remmass>0$}{
        Let $(i,\ell,u)$ be the top block of $\stack$.\;
        Set $\delta\leftarrow \min\{\remmass,u-\ell\}$.\;
        Increase $x^*_{i,t}$ by $\delta$.\;
        Replace the top block by $(i,\ell,u-\delta)$ if $u-\delta>\ell$, and pop it otherwise.\;
        Set $\remmass\leftarrow \remmass-\delta$.\;
    }
    If $\buymarg_t(\prelpsol)>0$, push the block $(t,\atpfracinv_t^-(\prelpsol),\atpfracinv_t(\prelpsol))$ onto $\stack$.\;
}
\KwOut{Refined solution $\{x^*_{i,j}\}_{0 \leq i < j \leq \horizon}$.}
\end{algorithm}

After \Cref{alg:stack-rematching} has produced $x^*$, for simplicity of the notation, we define
\[
    \buymarg_t := \buymarg_t(x^*),
    \qquad
    \sellmarg_t := \sellmarg_t(x^*),
    \qquad
    \atpfracinv_t := \atpfracinv_t(x^*),
    \qquad
    \atpfracinv_t^- := \atpfracinv_t^-(x^*) .
\]
To show the properties of \Cref{alg:stack-rematching}, we further define the following refined inventory positions for the refined solution $x^*$: for $i\in[\horizon]$ and $j=i+1,\ldots,\horizon+1$, we define
\[
    \atpfracinv_i(j) := \atpfracinv_i^-+\sum_{j'=j}^{\horizon} x^*_{i,j'} .
\]
Specifically, for the initial inventory index $0$, we define
\[
    \atpfracinv_0(j) := \sum_{j'=j}^{\horizon} x^*_{0,j'},
    \qquad j=1,\ldots,\horizon+1 .
\]
For $j\in[\horizon]$ and $i=0,1,\ldots,j$, we also define
\[
    \atpfracinv_j(i) := \atpfracinv_j^- + \sum_{i'=0}^{i-1} x^*_{i',j} .
\]
With the above notations, \Cref{lem:stack-rematching} is the core lemma for \Cref{alg:stack-rematching}.

\begin{restatable}[Stack rematching]{Lemma}{rematching}
\label{lem:stack-rematching}
The output $x^*$ of \Cref{alg:stack-rematching} satisfies the following:
\begin{enumerate}[label=(\roman*)]
    \item \label{item:stack-matching-i} $x^*$ is an optimal solution to \eqref{lp:prelim-bernoulli-atp}.
    \item \label{item:stack-matching-ii} For every $0\leq i<j\leq\horizon$ with $x^*_{i,j}>0$, we have $\atpfracinv_i(j)=\atpfracinv_j(i+1)$ and $\atpfracinv_i(j+1)=\atpfracinv_j(i)$, and therefore
    \[
    \atpfracinv_i(j)-\atpfracinv_i(j+1)=\atpfracinv_j(i+1)-\atpfracinv_j(i)=x^*_{i,j}.
    \]
    \item \label{item:stack-matching-iii} Every positive pair in the refined solution has nonnegative profit, i.e., $\sellprice_j-\buyprice_i\geq 0$ whenever $x^*_{i,j}>0$.
\end{enumerate}
\end{restatable}

We defer the proof of \Cref{lem:stack-rematching} to \Cref{sec:large-capacity-missing}, and first provide an intuitive way to understand notations $\atpfracinv_i(j)$ and $\atpfracinv_j(i)$, and the core statement \ref{item:stack-matching-ii} in \Cref{lem:stack-rematching}.

Note that after the marginal-preservation argument in the proof of \Cref{lem:stack-rematching}, the definitions of $\atpfracinv_t(j)$ and $\atpfracinv_t(i)$ guarantee $\atpfracinv_i(i+1)=\atpfracinv_i$ and $\atpfracinv_i(\horizon+1)=\atpfracinv_i^-$ for $i\in[\horizon]$, while $\atpfracinv_0(1)=\atpfracinv_0$ and $\atpfracinv_0(\horizon+1)=0$. Also, we have $\atpfracinv_j(0)=\atpfracinv_j^-$ and $\atpfracinv_j(j)=\atpfracinv_{j-1}$. Therefore, notations $\atpfracinv_t(j)$ and $\atpfracinv_t(i)$ can be viewed as an explicit way that shows how the fractional inventory moves from $\atpfracinv_{t-1}$ (after step $t-1$) to $\atpfracinv_{t}$ (after step $t$) for a fixed $t$:

\begin{enumerate}
    \item We first count the fractional sells to index $t$ from buy index $i<t$ in decreasing order of $i$. Therefore, notation $\atpfracinv_t(i)$ moves from $\atpfracinv_t(t)=\atpfracinv_{t-1}$ to $\atpfracinv_t(0)=\atpfracinv^-_t=\atpfracinv_{t-1}-\sellmarg_t$.
    \item Notation $\atpfracinv_t(0)$ is essentially equivalent to notation $\atpfracinv_t(\horizon+1)$. It intuitively means we finish counting the fractional sells, and switch to buys.
    \item Then, we count the fractional buys from index $t$ to sell index $j>t$ in decreasing order of $j$. Therefore, notation $\atpfracinv_t(j)$ moves from $\atpfracinv_t(\horizon+1)=\atpfracinv^-_t$ to $\atpfracinv_t(t+1)=\atpfracinv_t$.
\end{enumerate}

The core statement in \Cref{lem:stack-rematching} is \Cref{lem:stack-rematching}.\ref{item:stack-matching-ii}. It essentially suggests that for every $x^*_{i,j}>0$ in the refined solution $x^*$, the inventory levels $\atpfracinv_i(j)$ and $\atpfracinv_j(i)$ are exactly off by $x^*_{i,j}$. The correctness of \Cref{lem:stack-rematching}.\ref{item:stack-matching-ii} is guaranteed by the stack structure we use in \Cref{alg:stack-rematching}: the stack $\stack$ essentially records the current fractional inventory level, and the difference between $\atpfracinv_i(j)$ and $\atpfracinv_j(i)$ is exactly the amount of fractional inventory ($x^*_{i,j}$) we pop from $\stack$.

We also note that \Cref{lem:stack-rematching}.\ref{item:stack-matching-ii} is the core ingredient we need to prove \Cref{thm:large-atp}. It essentially suggests that if we use an algorithm similar to \Cref{alg:large-ocrs} for OCRS to round the LP solution $x^*$, for $x^*_{i,j}>0$, the buy action (buy from $i$) moves the inventory level from $\atpfracinv_i(j+1)$ to $\atpfracinv_i(j)=\atpfracinv_j(i+1)$, and the sell action (sell to $j$) moves the inventory level from $\atpfracinv_j(i+1)$ back to $\atpfracinv_j(i)=\atpfracinv_i(j+1)$. Since the probability of taking an action can be viewed as the change of the expectations of target inventory distributions, with the fractional inventory level serving as the center of the distributions, we may further apply the proof ideas in \Cref{thm:large-ocrs} to argue that the probabilities of proceeding the buy and sell actions from $x^*_{i,j}$ are discounted by the same $1-O(\sqrt{\log \atpinv/\atpinv})$ factor.

\subsubsection{\texorpdfstring{Rounding $x^*$}{Rounding x*}}

We now formally define the online rounding algorithm for solution $x^*$. We first introduce some notations we need for the rounding algorithm. Following the notation used in \Cref{subsec:large-ocrs}, we set
\[
    \eps=\sqrt{\frac{\log\atpinv}{\atpinv}},
    \qquad
    \ocrscompressfactor=1-2\eps,
    \qquad
    \ocrswindow=\eps\cdot\atpinv.
\]
Here, we note that the value of $\eps$ is defined using $\atpinv$, instead of $\atpcap$ used for the OCRS algorithm.

For every fractional inventory level $r\in[0,\atpcap]$, we define the corresponding compressed center as $\ocrscompressfactor\cdot r+\ocrswindow$. Then,
every such center lies in $[\ocrswindow,\atpcap-\ocrswindow]$. The lower bound is easy to observe, and for the upper bound, we have
\[
    \ocrscompressfactor\cdot r+\ocrswindow
    ~\leq~ \ocrscompressfactor\cdot\atpcap+\ocrswindow
    =\atpcap-2\eps\cdot\atpcap+\eps\cdot\atpinv
    ~\leq~ \atpcap-\eps\cdot\atpinv
    =\atpcap-\ocrswindow .
\]

We next define the target inventory distributions we use in the rounding algorithm. We use the same distribution family as in \Cref{subsec:large-ocrs}, but we repeat the definition here because the value of $\eps$ is different, and therefore $\ocrscompressfactor$ is also different. We define the base distribution by
\[
    \ocrsbasedist(z):=\frac{1-\ocrscompressfactor^{1/3}}{1+\ocrscompressfactor^{1/3}}
    \cdot\left(\ocrscompressfactor^{1/3}\right)^{|z|},
    \qquad z\in\mathbb Z .
\]
This is the same base distribution as in \Cref{subsec:large-ocrs}, except that $\eps$ is defined using $\atpinv$ here. For a center $c\in\mathbb R$, we define $m(c)=\lfloor c\rfloor$ and $r(c)=c-m(c)$, and let $\ocrsrawdist_c(\largeinv)$ be the linearly interpolated discrete Laplace distribution centered at $c$:
\[
    \ocrsrawdist_c(\largeinv)
    :=(1-r(c))\ocrsbasedist(\largeinv-m(c))+r(c)\ocrsbasedist(\largeinv-m(c)-1),
    \qquad \largeinv\in\mathbb Z .
\]
Again, this is the same untruncated distribution as in \Cref{subsec:large-ocrs}, except that the parameter $\ocrscompressfactor$ is defined using the new value of $\eps$. We define $\atptargetdist_c$ by truncating $\ocrsrawdist_c$ to the feasible inventory set $\{0,1,\ldots,\atpcap\}$ in the same way as \Cref{subsec:large-ocrs}: all mass below $0$ is moved to $0$, and all mass above $\atpcap$ is moved to $\atpcap$. The only difference from \Cref{subsec:large-ocrs} is that here $\atpcap$ does not appear in the definition of $\eps$.
Let $\atptargetcdf_c(\largeinv):=\sum_{\largeinv'=0}^{\largeinv}\atptargetdist_c(\largeinv')$ be the CDF of $\atptargetdist_c$, with the convention $\atptargetcdf_c(\largeinv)=0$ for $\largeinv<0$ and $\atptargetcdf_c(\largeinv)=1$ for $\largeinv\geq\atpcap$. We also use
\[
    \atptargetmean(c):=\sum_{\largeinv=0}^{\atpcap}\largeinv\cdot\atptargetdist_c(\largeinv)
\]
to denote the mean of $\atptargetdist_c$. For the fractional inventory path in \eqref{eq:large-atp-fractional-paths}, we define the compressed path and the corresponding target distributions as
\[
    \atpcompfracinv_t^-:=\ocrscompressfactor\cdot\atpfracinv_t^-+\ocrswindow,
    \qquad
    \atpcompfracinv_t:=\ocrscompressfactor\cdot\atpfracinv_t+\ocrswindow,
    \qquad
    \atptargetdist_t:=\atptargetdist_{\atpcompfracinv_t},
    \qquad
    \atptargetcdf_t:=\atptargetcdf_{\atpcompfracinv_t}.
\]
We also write $\atptargetcdf_t^-:=\atptargetcdf_{\atpcompfracinv_t^-}$. We also define the corresponding compressed positions by
\[
\atpcompfracinv_i(j):=\ocrscompressfactor\cdot\atpfracinv_i(j)+\ocrswindow,
\qquad
\atpcompfracinv_j(i):=\ocrscompressfactor\cdot\atpfracinv_j(i)+\ocrswindow .
\]

With the above notation, we give \Cref{alg:large-atp-rounding}, our rounding algorithm for $x^*$.

\begin{algorithm}[tbh]
\caption{\textsc{Large Capacity ATP Rounding}}
\label{alg:large-atp-rounding}
\KwIn{Refined solution $x^*$ given by \Cref{alg:stack-rematching}.}
Sample the initial inventory $\largeinv_0$ from $\atptargetdist_0$; assume we have $\largeinv_0$ initial copies of item.\;
\For{$t=1,\ldots,\horizon$}{
    If the tuple at $t$ is $(+\infty,0)$, \textbf{continue}.\;
    If $\requestprob_t=0$, mark the request as unused. Otherwise, mark the request as a sell with probability $\sellmarg_t/\requestprob_t$, as a buy with probability $\buymarg_t/\requestprob_t$, and as unused otherwise.\;
    \If{the request is marked as a sell}{
        If the current inventory level is $\largeinv\geq 1$, sell with probability
        \[
            \frac{\atptargetcdf_t^-(\largeinv-1)-\atptargetcdf_{t-1}(\largeinv-1)}{\sellmarg_t\cdot \atptargetdist_{t-1}(\largeinv)}.
        \]\endgraf
        If the current inventory level is $0$, reject the sell.\;
    }
    \If{the request is marked as a buy}{
        If the current inventory level is $\largeinv\leq \atpcap-1$, buy with probability
        \[
            \frac{\atptargetcdf_t^-(\largeinv)-\atptargetcdf_t(\largeinv)}{\buymarg_t\cdot \atptargetdist_{t-1}(\largeinv)}.
        \]\endgraf
        If the current inventory level is $\atpcap$, reject the buy.\;
    }
}
If $\largeinv_0>\atpinv$, exclude the profit gained in the algorithm.\;
\end{algorithm}

\Cref{alg:large-atp-rounding} is almost identical to \Cref{alg:large-ocrs}, with extra refinement needed for ATP problems. Here, a crucial difference is that the ATP instance has an extra initial inventory upper bound $\atpinv$, which is different from the overall capacity upper bound $\atpcap$. Throughout \Cref{alg:large-atp-rounding}, we initially assume that this upper bound $\atpinv$ does not exist; moreover, the \Cref{lem:large-atp-rounding-invariant} we will present next is also established under this assumption. It is only at the very end, when calculating the profit of \Cref{alg:large-atp-rounding}, that we exclude the profit generated when the initial inventory $\largeinv_0$ exceeds this upper bound $\atpinv$, i.e., the real algorithm we run  performs trades suggested by \Cref{alg:large-atp-rounding} only when $\largeinv_0 \leq \atpinv$; when $\largeinv_0 > \atpinv$, the real algorithm simply terminates. Now, we present \Cref{lem:large-atp-rounding-invariant}, which gives similar statements for \Cref{alg:large-ocrs}:

\begin{restatable}{Lemma}{invariant}
\label{lem:large-atp-rounding-invariant}
\Cref{alg:large-atp-rounding} is well-defined and, after time $t$, the inventory distribution is exactly $\atptargetdist_t$. Moreover, we have
\[
    \Pr{\text{sell at }t}=\atptargetmean(\atpcompfracinv_{t-1})-\atptargetmean(\atpcompfracinv_t^-),
    \qquad
    \Pr{\text{buy at }t}=\atptargetmean(\atpcompfracinv_t)-\atptargetmean(\atpcompfracinv_t^-).
\]
\end{restatable}

We defer the proof of \Cref{lem:large-atp-rounding-invariant} to \Cref{sec:large-capacity-missing}, as it is almost identical to the proofs of the same
arguments for \Cref{alg:large-ocrs}. Next, we show that excluding the profit generated from the invalid initial inventory only causes a small loss.

\pagebreak[2]
\begin{Lemma}[Loss from invalid initializations]
    \label{lma:large-atp-excluded}
Let (random variable) $\alg^+$ denote the profit gained in \Cref{alg:large-atp-rounding} before the final exclusion step, and let $\alg$ denote the profit after the exclusion step. The expected profit excluded by \Cref{alg:large-atp-rounding} satisfies
\[
    \E\!\left[\alg^+\cdot\one[\largeinv_0>\atpinv]\right]
    ~\leq~ 2\eps\cdot \lp(\prelpsol).
\]
Consequently,
\[
    \E[\alg]~\geq~\E[\alg^+]-2\eps\cdot \lp(\prelpsol).
\]
\end{Lemma}

The proof of \Cref{lma:large-atp-excluded} relies on the following \Cref{clm:laplace-tail}.

\begin{restatable}{Claim}{tail}
    \label{clm:laplace-tail}
    Let $\largeinv_0$ be the initial inventory of \Cref{alg:large-atp-rounding} independently drawn from $\atptargetdist_0$. Then, when $\atpinv$ is sufficiently large, we have
    \[
    \E \big[ \largeinv_0 \cdot \one[\largeinv_0 > \atpinv]\big] ~\leq~ 2\eps \cdot \atpinv.
    \]
\end{restatable}

We defer the proof of \Cref{clm:laplace-tail} to \Cref{sec:large-capacity-missing}, and first use \Cref{clm:laplace-tail} to prove \Cref{lma:large-atp-excluded}.

\begin{proof}[Proof of \Cref{lma:large-atp-excluded}]
For $u\in[0,\atpcap]$, let $V(u)$ be the optimum value of the LP relaxation \eqref{lp:prelim-bernoulli-atp} when the initial-inventory constraint is changed from $\buymarg_0(x)\leq\atpinv$ to $\buymarg_0(x)\leq u$, with all other parameters unchanged. Note that when $u \geq \atpinv$, scaling the optimal solution of \eqref{lp:prelim-bernoulli-atp} with initial inventory constraint $\buymarg_0(x)\leq u$ to $\buymarg_0(x)\leq \atpinv$ by a factor of $\nicefrac{\atpinv}{u}$ gives a feasible solution of \eqref{lp:prelim-bernoulli-atp} with initial inventory constraint $\buymarg_0(x)\leq\atpinv$. Therefore, there must be
\begin{equation}
\label{eq:large-atp-V-scaling}
    V(u)~\leq~\frac{u}{\atpinv}\cdot V(\atpinv)~=~ \frac{u}{\atpinv} \cdot \lp(\prelpsol),
\end{equation}
where the equality follows the definition of $\prelpsol$.

Note that when the initial inventory $\largeinv_0$ becomes $u$, the expected profit of \Cref{alg:large-atp-rounding} cannot exceed $V(u)$, as $V(u)$ upper-bounds the expected profit from an even stronger optimal offline algorithm. Therefore, there must be
\[
    \E\!\left[\alg^+\mid \largeinv_0=u\right]~\leq~V(u).
\]
Combining the above inequality with \eqref{eq:large-atp-V-scaling} gives
\[
    \E\!\left[\alg^+\cdot\one[\largeinv_0>\atpinv]\right]
    ~\leq~ \lp(\prelpsol)\cdot
    \E\!\left[\frac{\largeinv_0}{\atpinv}\cdot\one[\largeinv_0>\atpinv]\right].
\]
Now, we apply \Cref{clm:laplace-tail} to the RHS of the above inequality, which gives
\[
\E\big[\alg^+\cdot \one[\largeinv_0 > \atpinv] \big] ~\leq~ 2\eps \cdot \lp(\prelpsol).
\]
This proves the first statement. The second follows because
\[
    \alg
    =\alg^+\cdot\mathbf{1}_{\{\largeinv_0\leq\atpinv\}}
    =\alg^+-\alg^+\cdot\one[\largeinv_0>\atpinv]. \qedhere
\]
\end{proof}

With \Cref{lem:large-atp-rounding-invariant} and \Cref{lma:large-atp-excluded}, we are ready to prove \Cref{thm:large-atp}.

\begin{proof}[Proof of \Cref{thm:large-atp}]
Assume first that $\atpinv$ is sufficiently large. We solve the LP relaxation \eqref{lp:prelim-bernoulli-atp}, apply \Cref{alg:stack-rematching} to obtain the refined optimal solution $x^*$, and then run \Cref{alg:large-atp-rounding}. When $\largeinv_0\leq\atpinv$, the assumed initial inventory can be implemented by keeping $\largeinv_0$ initial copies and discarding the remaining $\atpinv-\largeinv_0$ copies at zero revenue. When $\largeinv_0>\atpinv$, the implementable algorithm takes no real action, and the final step of \Cref{alg:large-atp-rounding} excludes the profit generated from this case. Therefore, it remains to show the performance of \Cref{alg:large-atp-rounding}.

Let $\alg^+$ be the profit of \Cref{alg:large-atp-rounding} before the final exclusion step. We will show that
\[
    \E[\alg^+]
    ~\geq~ (1-3\eps)\cdot\lp(x^*)
    =(1-3\eps)\cdot\lp(\prelpsol),
\]
where the equality uses \Cref{lem:stack-rematching}.\ref{item:stack-matching-i}. Then, after subtracting the excluded profit by \Cref{lma:large-atp-excluded}, we have
\[
\E[\alg] ~\geq~ (1 - 5\eps) \cdot \lp(\prelpsol) ~=~ \left(1 - 5\sqrt{\frac{\log \atpinv}{\atpinv}}\right) \cdot \lp(\prelpsol),
\]
which implies a $1-O(\sqrt{\log \atpinv/\atpinv})$ since
  \eqref{lp:prelim-bernoulli-atp} is a relaxation of the offline optimum by \Cref{lem:prelim-bernoulli-atp-lp-relaxation}.

It remains to show that $\E[\alg^+]$ is at least $(1-3\eps)\cdot\lp(x^*)$. We start from decomposing the mean changes from \Cref{lem:large-atp-rounding-invariant} into the layer-by-layer changes. For $j\in[\horizon]$, since $\atpfracinv_j(0)=\atpfracinv_j^-$ and $\atpfracinv_j(j)=\atpfracinv_{j-1}$, we have
\begin{equation}
\label{eq:large-atp-sell-telescope}
    \atptargetmean(\atpcompfracinv_{j-1})-\atptargetmean(\atpcompfracinv_j^-)
    =\sum_{i=0}^{j-1}
    \left(\atptargetmean(\atpcompfracinv_j(i+1))-\atptargetmean(\atpcompfracinv_j(i))\right).
\end{equation}
Similarly, for $i\in[\horizon]$, since $\atpfracinv_i(i+1)=\atpfracinv_i$ and $\atpfracinv_i(\horizon+1)=\atpfracinv_i^-$, we have
\begin{equation}
\label{eq:large-atp-buy-telescope}
    \atptargetmean(\atpcompfracinv_i)-\atptargetmean(\atpcompfracinv_i^-)
    =\sum_{j=i+1}^{\horizon}
    \left(\atptargetmean(\atpcompfracinv_i(j))-\atptargetmean(\atpcompfracinv_i(j+1))\right).
\end{equation}
By \Cref{lem:stack-rematching}.\ref{item:stack-matching-ii}, for every $0\leq i<j\leq\horizon$, the sell-side layer and the buy-side layer are matched. More precisely, if $x^*_{i,j}>0$, then
\[
    \atptargetmean(\atpcompfracinv_j(i+1))-\atptargetmean(\atpcompfracinv_j(i))
    =
    \atptargetmean(\atpcompfracinv_i(j))-\atptargetmean(\atpcompfracinv_i(j+1)).
\]
If $x^*_{i,j}=0$, both sides of the corresponding layer contribution are zero. Therefore, by combining \eqref{eq:large-atp-sell-telescope} and \eqref{eq:large-atp-buy-telescope}, we can write the expected profit before the final exclusion step as
\begin{align}
\label{eq:large-atp-profit-layered}
    \E[\alg^+]
    &=\sum_{j=1}^{\horizon}\sellprice_j\cdot\Pr{\text{sell at }j}
    -\sum_{i=1}^{\horizon}\buyprice_i\cdot\Pr{\text{buy at }i} \nonumber\\
    &=\sum_{j=1}^{\horizon}\sellprice_j\cdot\big(\atptargetmean(\atpcompfracinv_{j-1})-\atptargetmean(\atpcompfracinv_j^-)\big)
    -\sum_{i=1}^{\horizon}\buyprice_i\cdot\big(\atptargetmean(\atpcompfracinv_i)-\atptargetmean(\atpcompfracinv_i^-)\big) \nonumber\\
    &=\sum_{i=0}^{\horizon-1}\sum_{j=i+1}^{\horizon}
    (\sellprice_j-\buyprice_i)\cdot
    \left(\atptargetmean(\atpcompfracinv_i(j))-\atptargetmean(\atpcompfracinv_i(j+1))\right),
\end{align}
where the terms with $i=0$ are valid because $\buyprice_0=0$.

For every $0\leq i<j\leq\horizon$, the two centers $\atpcompfracinv_i(j+1)$ and $\atpcompfracinv_i(j)$ lie in $[\ocrswindow,\atpcap-\ocrswindow]$, and
\[
    \atpcompfracinv_i(j)-\atpcompfracinv_i(j+1)
    =\ocrscompressfactor\cdot\big(\atpfracinv_i(j)-\atpfracinv_i(j+1)\big)
    =\ocrscompressfactor\cdot x^*_{i,j}.
\]
Therefore, by \Cref{clm:large-ocrs-mean-slope}\footnote{Although $\eps$ is now defined using $\atpinv$ and the target distributions $\atptargetdist_c$ are truncated to $\{0,1,\ldots,\atpcap\}$, the proof of \Cref{clm:large-ocrs-mean-slope} does not use the particular formula $\eps=\sqrt{\log \ocrscap/\ocrscap}$. It only uses the same target distribution family, the same geometric tail calculation with parameter $\ocrscompressfactor^{1/3}$, and the fact that the center is away from the two boundaries by $\ocrswindow$. Thus the claim applies here with $\ocrscap$ replaced by $\atpcap$.}, we have
\begin{equation}
\label{eq:large-atp-layer-slope}
    \atptargetmean(\atpcompfracinv_i(j))-\atptargetmean(\atpcompfracinv_i(j+1))
    ~\geq~ (1-\eps)\cdot\ocrscompressfactor\cdot x^*_{i,j}
    ~\geq~ (1-3\eps)\cdot x^*_{i,j}.
\end{equation}
Since \Cref{lem:stack-rematching}.\ref{item:stack-matching-iii} guarantees that every coefficient $\sellprice_j-\buyprice_i$ in \eqref{eq:large-atp-profit-layered} is nonnegative, combining \eqref{eq:large-atp-profit-layered} with \eqref{eq:large-atp-layer-slope} gives
\[
    \E[\alg^+]
    ~\geq~ (1-3\eps)\cdot
    \sum_{i=0}^{\horizon-1}\sum_{j=i+1}^{\horizon}
    (\sellprice_j-\buyprice_i)\cdot x^*_{i,j}
    =(1-3\eps)\cdot\lp(x^*). \qedhere
\]
\end{proof}

\paragraph{AI Statements.} The authors developed the idea of predetermining target inventory distributions based on the fractional inventory, as well as the $3$-competitive algorithm for the unit capacity case (\Cref{thm:ATP_unit_capacity}). Gemini 3.1 Pro was then used to assist in finding the discrete Laplace distributions for the large capacity case. Additionally, AI tools (Gemini 3.1 Pro and GPT-5.5) were used to improve the paper's writing, including generating \Cref{sec:atp-general} given the proofs of the Bernoulli case, and to check for potential proof errors. The authors have verified all arguments and take full responsibility for the entire content of the paper.

{\small
\newcommand{\etalchar}[1]{$^{#1}$}

}

\appendix

\section{Generalizing Asymmetric Trading Prophets Beyond Bernoulli}
\label{sec:atp-general}

In Sections~\ref{sec:unit-capacity} and~\ref{sec:large-capacity-ocrs-and-atp}, we focus on Bernoulli ATP instances.  In this section, we explain how the ATP parts of those arguments extend to general ATP instances whose request distributions have finite support.  The results we will present in this section are identical to the results in Sections~\ref{sec:unit-capacity} and~\ref{sec:large-capacity-ocrs-and-atp}: we prove a $3$-competitive algorithm for unit capacity, and a $1 + O(\sqrt{\log \atpinv/\atpinv})$-competitive algorithm for large capacity.  The OCRS results from the main text continue to provide the rounding primitives; the additional bookkeeping here is only to keep track of which realized type of a request generates the buy or sell action, and hence which price should be charged or collected.

\paragraph{General ATP instances.}
For every real request $t\in[\horizon]$, assume without loss of generality that the distribution $\atpdist_t$ has support size exactly $K$. Specifically, we have
\[
    \pr_{(b_t, s_t) \sim \D_t}[(\buyprice_t,\sellprice_t)=(\buyprice_t^k,\sellprice_t^k)] = \requestprob_{t,k},
    \qquad k\in[K] .
\]
We do not impose any relation between $\buyprice_t^k$ and $\sellprice_t^k$ for the same type $k$; the only convention we use is that finite buying costs and selling revenues are nonnegative.  We also allow a null type, such as $(+\infty,0)$, in the support.   We introduce a special initial source $0$ with distribution $\D_0$.  One of the $K$ types of $\D_0$ is denoted by $\bot$, has probability $\requestprob_{0,\bot}=1$, and satisfies $\buyprice_0^{\bot}=\sellprice_0^{\bot}=0$; all other initial types have probability zero.  We allow the decision maker to buy at most $\atpinv$ initial copies.

\paragraph{LP Relaxation for general ATP instances.}
We write the LP using the same $K$-element type label set $[K]$ for the initial source and for every real request; for the initial distribution, one of these labels is written as $\bot$.  For every $0\le i<j\le \horizon$ and $k,\ell\in[K]$, the variable $x_{i,j,k,\ell}$ denotes the fractional amount of inventory acquired from type $k$ of request $i$ and sold to type $\ell$ of request $j$.  When $i=0$, this acquisition uses the initial inventory.  Recall that the initial distribution $\D_0$ has one zero-cost type, denoted by $\bot$, with probability $1$, and the other initial types have probability $0$; the constraints below force all zero-probability initial types to carry no mass.  We set $\buyprice_0^k=0$ for all initial types $k\in[K]$, which is harmless for the same reason.

For a feasible solution $x$, define the type-wise buy and sell marginals by
\[
    \buymarg_{i,k}(x)
    :=\sum_{j=i+1}^{\horizon}\sum_{\ell=1}^{K}x_{i,j,k,\ell},
    \qquad
    0\le i\le \horizon,\; k\in[K],
\]
where the sum is empty when $i=\horizon$, and
\[
    \sellmarg_{j,\ell}(x)
    :=\sum_{i=0}^{j-1}\sum_{k=1}^{K}x_{i,j,k,\ell},
    \qquad
    j\in[\horizon],\; \ell\in[K].
\]
We also set $\sellmarg_{0,k}(x)=0$ for every $k\in[K]$, and write
\[
    \buymarg_t(x):=\sum_{k=1}^{K}\buymarg_{t,k}(x),
    \qquad
    \sellmarg_t(x):=\sum_{k=1}^{K}\sellmarg_{t,k}(x),
    \qquad t=0,1,\ldots,\horizon .
\]
By the definitions of these type-wise marginals, we define the following objective value $\lp(x)$ for this section in the shorter marginal form:
\[
    \lp(x)
    :=\sum_{t=1}^{\horizon}\sum_{k=1}^{K}
        \Big(\sellmarg_{t,k}(x)\cdot\sellprice_t^k
        -\buymarg_{t,k}(x)\cdot\buyprice_t^k\Big),
\]
where the cost of initial inventory is omitted because the only usable initial type has zero cost.  The LP relaxation for general ATP instances is
\begin{align}
& \text{maximize}   & \lp(x) && \tag{$\text{LP}_{\textsc{General}}$}\label{lp:finite-support-atp} \\
& \text{subject to} & \buymarg_{t,k}(x)+\sellmarg_{t,k}(x) &\leq \requestprob_{t,k}, && \forall t\in[\horizon],\; k\in[K], \notag \\
&                   & \buymarg_{0,k}(x) &\leq \atpinv\cdot\requestprob_{0,k}, && \forall k\in[K], \notag \\
&                   & \sum_{i=0}^{t-1}\sum_{j=t}^{\horizon}
    \sum_{k=1}^{K}\sum_{\ell=1}^{K}
    x_{i,j,k,\ell} &\leq \atpcap, && \forall t\in[\horizon], \notag \\
&                   & x_{i,j,k,\ell} &\geq 0, && \forall 0\le i<j\le\horizon,\; k,\ell\in[K]. \notag
\end{align}
The first constraint says that, when type $k$ of a real request $t$ is realized, the LP can use it as a buy endpoint or as a sell endpoint with total probability at most $\requestprob_{t,k}$.  The second constraint encodes the initial inventory: since $\requestprob_{0,\bot}=1$ and all other initial types have probability zero, it allows at most $\atpinv$ initial copies of the useful initial type and rules out the null initial types.  The third constraint is the capacity constraint across every boundary immediately before a request.  Equivalently, $\lp(x)$ is the edge-pair objective $\sum_{0\le i<j\le\horizon}\sum_{k=1}^{K}\sum_{\ell=1}^{K}x_{i,j,k,\ell}\cdot(\sellprice_j^\ell-\buyprice_i^k)$.

The fractional inventory path is
\[
    \atpfracinv_t(x)
    :=\buymarg_0(x)
      +\sum_{\tau=1}^t\big(\buymarg_\tau(x)-\sellmarg_\tau(x)\big),
    \qquad t=0,1,\ldots,\horizon .
\]
Equivalently, for $t<\horizon$,
\[
    \atpfracinv_t(x)
    =\sum_{i=0}^{t}\sum_{j=t+1}^{\horizon}
      \sum_{k=1}^{K}\sum_{\ell=1}^{K}x_{i,j,k,\ell},
\]
and $\atpfracinv_\horizon(x)=0$.  Hence the constraints of \eqref{lp:finite-support-atp} imply $\atpfracinv_t(x)\in[0,\atpcap]$ for every $t$, and $\atpfracinv_0(x)\le\atpinv$.

\begin{Lemma}[Relaxation]
\label{lem:finite-support-atp-lp-relaxation}
For every general ATP instance with ATP capacity $\atpcap$ and ATP initial inventory $\atpinv$, the optimum value of \eqref{lp:finite-support-atp} is at least the expected profit of the optimal offline algorithm.
\end{Lemma}

\begin{proof}
Fix any realization and any offline policy.  Whenever the policy sells an item to type $\ell$ of request $j$, we match this sale to the earlier time and type at which the item was acquired: either the initial source $(0,\bot)$, or some realized type $k$ of an earlier request $i<j$.  Taking expectations over the request realizations and the randomness of the policy gives variables $x_{i,j,k,\ell}$, where $i=0$ and $k=\bot$ represent acquisition from the initial source.

For every real type $(t,k)$, the event that this type is realized has probability $\requestprob_{t,k}$, and conditional on this event the policy can take at most one of buy, sell, and skip.  Therefore the request-type constraint $\buymarg_{t,k}(x)+\sellmarg_{t,k}(x)\le \requestprob_{t,k}$ holds.  The initial constraints hold because the policy starts with only $\atpinv$ initial copies, all of which are represented by the special type $\bot$: hence $\buymarg_{0,\bot}(x)\le\atpinv$ and $\buymarg_{0,k}(x)=0$ for every $k\neq\bot$.  For the capacity constraint, the left-hand side at boundary $t$ is the expected number of recorded items that were acquired before $t$ and will be sold at or after $t$.  This number is at most the expected inventory of the offline policy at that boundary, and hence at most $\atpcap$.

Finally, the objective of the constructed LP solution is the expected revenue of all matched sales minus the expected cost of the matched purchases.  Bought items that are never sold only decrease the policy's profit, since buying costs are nonnegative, and are not recorded in the LP.  Thus the LP value of the constructed solution is at least the policy's expected profit.  Optimizing over feasible LP solutions proves the lemma.
\end{proof}

\subsection{The unit-capacity case}
\label{subsec:finite-support-unit-atp}

We first give a $3$-competitive algorithm for general ATP instances with $\atpcap=\atpinv=1$. To be specific, we show the following:

\begin{Theorem}
\label{thm:finite-support-unit-atp}
For every general ATP instance with $\atpcap=\atpinv=1$, there exists an online algorithm whose expected profit is at least $\nicefrac{1}{3}$ times the expected offline optimum.
\end{Theorem}

Our main idea is to still use the unit-capacity OCRS algorithm (\Cref{alg:unit-ocrs}) as a black box. Here, the main challenge is that \Cref{alg:unit-ocrs} essentially corresponds to the Bernoulli variant of the ATP problem, but there might be multiple types in a general ATP instance. Our main idea to resolve this challenge is to use the total marginals $\buymarg_t$ and $\sellmarg_t$ as the decrease and increase probabilities of the OCRS action. Now, we prove \Cref{thm:finite-support-unit-atp}.

\begin{proof}
Let $x^*$ be an optimal solution to \eqref{lp:finite-support-atp} with $\atpcap=\atpinv=1$.  For simplicity of the proof, in this section we write $\buymarg_{t,k}=\buymarg_{t,k}(x^*)$ and $\sellmarg_{t,k}=\sellmarg_{t,k}(x^*)$, and similarly define the total marginals $\buymarg_t$ and $\sellmarg_t$.

We first construct a virtual two-sided OCRS instance and then simulate its random actions using the real arrivals.  The virtual OCRS instance has initial fractional inventory $\ocrsfracinv_0=\buymarg_0$.  At time $t$, the distribution $\ocrsdist_t$ is defined by
\[
    \pr_{X_t\sim\ocrsdist_t}[X_t=-1]=\sellmarg_t,
    \qquad
    \pr_{X_t\sim\ocrsdist_t}[X_t=+1]=\buymarg_t,
\]
and $\pr[X_t=0]=1-\sellmarg_t-\buymarg_t$.  This is a valid distribution since
\[
    \sellmarg_t+\buymarg_t
    =\sum_{k=1}^{K}\big(\sellmarg_{t,k}+\buymarg_{t,k}\big)
    \leq \sum_{k=1}^{K}\requestprob_{t,k}=1 .
\]
The fractional inventory after requests $1,\ldots,t$ is
\[
    \ocrsfracinv_t
    =\buymarg_0+
      \sum_{\tau=1}^t(\buymarg_\tau-\sellmarg_\tau)
    =\sum_{j=t+1}^{\horizon}\sum_{\ell=1}^{K}x^*_{0,j,\bot,\ell}
     +\sum_{i=1}^{t}\sum_{j=t+1}^{\horizon}\sum_{k=1}^{K}\sum_{\ell=1}^{K}
        x^*_{i,j,k,\ell} .
\]
Therefore $\ocrsfracinv_t\in[0,1]$ for every $t$, and the virtual OCRS instance is feasible.

We simulate this OCRS instance online.  When type $k$ of request $t$ is realized, independently mark the request as a sell with probability $\sellmarg_{t,k}/\requestprob_{t,k}$, as a buy with probability $\buymarg_{t,k}/\requestprob_{t,k}$, and as unused otherwise.  If $\requestprob_{t,k}=0$, the type never appears and the corresponding rule is irrelevant.  The probabilities are well-defined by the type-wise request constraint in \eqref{lp:finite-support-atp}.  If the request is marked as a sell, feed $X_t=-1$ to \Cref{alg:unit-ocrs}; if it is marked as a buy, feed $X_t=+1$; otherwise feed $X_t=0$.  It is straightforward to verify that $X_t$ follows distribution $\ocrsdist_t$, and the random actions remain independent across requests.

The trading algorithm implements the decision of \Cref{alg:unit-ocrs}.  It keeps the initial copy exactly when the OCRS starts with inventory $1$, and otherwise disposes of it at zero revenue.  If the OCRS accepts a decrement action generated by type $k$ of request $t$, the algorithm sells at revenue $\sellprice_t^k$; if it accepts an increment action generated by type $k$, the algorithm buys at cost $\buyprice_t^k$.  The feasibility guarantee of the OCRS ensures that the trading inventory always remains in $\{0,1\}$.

It remains to compute the profit.  \Cref{thm:unit-ocrs} guarantees that, conditional on a decrement action being generated at time $t$, \Cref{alg:unit-ocrs} accepts it with probability exactly $\nicefrac{1}{3}$; the same holds for increment actions.  The current inventory before time $t$ is independent of the realized type of request $t$ and of the extra marking randomness.  Hence, for every type $k\in[K]$,
\[
    \pr[\text{sell type }k\text{ at }t]
    =\requestprob_{t,k}\cdot\frac{\sellmarg_{t,k}}{\requestprob_{t,k}}\cdot\frac13
    =\frac13\sellmarg_{t,k},
\]
and similarly $\pr[\text{buy type }k\text{ at }t]=\frac13\buymarg_{t,k}$.  Therefore the expected profit is
\[
    \frac13\sum_{t=1}^{\horizon}\sum_{k=1}^{K}
        \sellmarg_{t,k}\cdot\sellprice_t^k
    -\frac13\sum_{t=1}^{\horizon}\sum_{k=1}^{K}
        \buymarg_{t,k}\cdot\buyprice_t^k
    =\frac13\lp(x^*),
\]
which implies a $3$-competitiveness.
\end{proof}

\subsection{The large-capacity case}
\label{subsec:finite-support-large-atp}

We now extend the large-capacity ATP algorithm from \Cref{subsec:large-atp}.  To be specific, we prove the following \Cref{thm:finite-support-large-atp} in this subsection.

\begin{Theorem}
\label{thm:finite-support-large-atp}
For every general ATP instance with initial inventory $\atpinv$ and capacity $\atpcap\geq\atpinv$, there exists an online algorithm that achieves a $1-O(\sqrt{\log\atpinv/\atpinv})$ approximation.
\end{Theorem}

\paragraph{Stack rematching for general ATP instances.} To prove \Cref{thm:finite-support-large-atp}, our first step is to perform the same stack-style matching idea to refine the optimal solution $x^\circ$ for a general ATP instance. We first introduce some notations needed by the generalized stack rematching step. Throughout this subsection, let $x^\circ$ be an optimal solution to \eqref{lp:finite-support-atp}.  For any feasible solution $x$, we define the coarse fractional inventory path by
\[
    \atpfracinv_0(x):=\buymarg_0(x),
    \qquad
    \atpfracinv_t^-(x):=\atpfracinv_{t-1}(x)-\sellmarg_t(x),
    \qquad
    \atpfracinv_t(x):=\atpfracinv_t^-(x)+\buymarg_t(x).
\]
By the constraints from \eqref{lp:finite-support-atp}, there must be $\atpfracinv_t(x),\atpfracinv_t^-(x)\in[0,\atpcap]$ for every $t$, and $\atpfracinv_0(x)\leq \atpinv$, and $\atpfracinv_\horizon(x)=0$.

We also define type-refined sell and buy positions for any feasible solution $x$ by
\[
    \atpfracinv^{s}_{t,0}(x):=\atpfracinv_{t-1}(x),
    \qquad
    \atpfracinv^{s}_{t,k}(x):=\atpfracinv^{s}_{t,k-1}(x)-\sellmarg_{t,k}(x)
    \quad(k=1,\ldots,K),
\]
and
\[
    \atpfracinv^{b}_{t,0}(x):=\atpfracinv_t^-(x),
    \qquad
    \atpfracinv^{b}_{t,k}(x):=\atpfracinv^{b}_{t,k-1}(x)+\buymarg_{t,k}(x)
    \quad(k=1,\ldots,K).
\]
Thus $\atpfracinv^{s}_{t,K}(x)=\atpfracinv_t^-(x)$ and $\atpfracinv^{b}_{t,K}(x)=\atpfracinv_t(x)$.

 The stack rematching algorithm is provided in \Cref{alg:type-stack-rematching}, and we give \Cref{lem:type-stack-rematching} as the main lemma for \Cref{alg:type-stack-rematching}, which shows our general stack rematching algorithm generates an optimal solution with matching inventory level for each fractional trade.

\begin{algorithm}[tbh]
\caption{\textsc{Type-Refined Stack Rematching}}
\label{alg:type-stack-rematching}
\KwIn{Optimal solution $x^\circ$ of \eqref{lp:finite-support-atp}}
Initialize $x^*_{i,j,k,\ell}=0$ for all $0\leq i<j\leq\horizon$ and $k,\ell\in[K]$. Initialize an empty stack $\stack$ and an empty set of pieces $\pieces$.\;
If $\buymarg_0(x^\circ)>0$, push the block $(0,\bot,0,\buymarg_0(x^\circ))$ onto $\stack$, where the four coordinates are the buy time, the buy type, the lower endpoint, and the upper endpoint of the occupied inventory interval.\;
\For{$t=1,\ldots,\horizon$}{
    \For{$\ell=1,\ldots,K$}{
        Set $\remmass\leftarrow \sellmarg_{t,\ell}(x^\circ)$.\;
        \While{$\remmass>0$}{
            Let $(i,k,r,u)$ be the top block of $\stack$.\;
            Set $\delta\leftarrow \min\{\remmass,u-r\}$.\;
            Add the piece $(i,k,t,\ell,u-\delta,\delta)$ to $\pieces$ and increase $x^*_{i,t,k,\ell}$ by $\delta$.\;
            Replace the top block by $(i,k,r,u-\delta)$ if $u-\delta>r$, and pop it otherwise.\;
            Set $\remmass\leftarrow \remmass-\delta$.\;
        }
    }
    \For{$k=1,\ldots,K$}{
        If $\buymarg_{t,k}(x^\circ)>0$, push the block $(t,k,\atpfracinv^{b}_{t,k-1}(x^\circ),\atpfracinv^{b}_{t,k}(x^\circ))$ onto $\stack$.\;
    }
}
\KwOut{Refined solution $x^*$ and the set of pieces $\pieces$}
\end{algorithm}

After \Cref{alg:type-stack-rematching} has produced $x^*$, for simplicity of the notation, we define
\[
    \buymarg_{t,k}:=\buymarg_{t,k}(x^*),
    \qquad
    \sellmarg_{t,k}:=\sellmarg_{t,k}(x^*),
    \qquad
    \buymarg_t:=\buymarg_t(x^*),
    \qquad
    \sellmarg_t:=\sellmarg_t(x^*) .
\]
We also define
\[
    \atpfracinv_t:=\atpfracinv_t(x^*),
    \qquad
    \atpfracinv_t^-:=\atpfracinv_t^-(x^*),
    \qquad
    \atpfracinv^s_{t,k}:=\atpfracinv^s_{t,k}(x^*),
    \qquad
    \atpfracinv^b_{t,k}:=\atpfracinv^b_{t,k}(x^*) .
\]

\begin{Lemma}[Type-refined stack rematching]
\label{lem:type-stack-rematching}
The output $x^*$ of \Cref{alg:type-stack-rematching} satisfies the following:
\begin{enumerate}[label=(\roman*)]
    \item \label{item:type-stack-matching-i} $x^*$ is an optimal solution to \eqref{lp:finite-support-atp}, and $\lp(x^*)=\lp(x^\circ)$.
    \item \label{item:type-stack-matching-ii} For every piece $p=(i,k,j,\ell,r,\delta)\in\pieces$, the same inventory interval $[r,r+\delta]$ is used on both sides of the match: the buy of type $k$ at time $i$ increases the fractional inventory from $r$ to $r+\delta$, and the sell of type $\ell$ at time $j$ decreases it from $r+\delta$ to $r$.  Moreover, for each sell endpoint $(j,\ell)$, the pieces with this sell endpoint partition $[\atpfracinv^s_{j,\ell},\atpfracinv^s_{j,\ell-1}]$; for each real buy endpoint $(i,k)$, the pieces with this buy endpoint partition $[\atpfracinv^b_{i,k-1},\atpfracinv^b_{i,k}]$; and the pieces with initial buy endpoint $(0,\bot)$ partition $[0,\buymarg_0]$.
    \item \label{item:type-stack-matching-iii} Every positive piece has nonnegative profit, i.e., $\sellprice_j^\ell-\buyprice_i^k\geq 0$ whenever $(i,k,j,\ell,r,\delta)\in\pieces$.
\end{enumerate}
\end{Lemma}

Before proving \Cref{lem:type-stack-rematching}, we first record the stack invariant that underlies all parts of the lemma.  At any point in \Cref{alg:type-stack-rematching}, the stack should be viewed as the current fractional inventory, decomposed into layers.  Processing a sell type removes layers from the top of the stack, while processing a buy type adds a new layer on top.  The next proof makes this intuition precise.

\begin{proof}[Proof of \Cref{lem:type-stack-rematching}]
We first record the stack invariant that will be used throughout the proof.  After the sell types $1,\ldots,\ell$ of request $t$ are processed, the stack consists exactly of the currently unmatched fractional inventory layers, and these layers partition the interval $[0,\atpfracinv^s_{t,\ell}(x^\circ)]$.  After all sell types and then the buy types $1,\ldots,k$ of request $t$ are processed, the stack partitions $[0,\atpfracinv^b_{t,k}(x^\circ)]$.  Moreover, during sell type $(t,\ell)$, the pieces that are popped from the stack partition the interval $[\atpfracinv^s_{t,\ell}(x^\circ),\atpfracinv^s_{t,\ell-1}(x^\circ)]$.

We prove the invariant by induction over the conceptual substeps.  The base case is the initial source: if $\buymarg_0(x^\circ)>0$, the stack contains the block $[0,\buymarg_0(x^\circ)]=[0,\atpfracinv_0(x^\circ)]$, and otherwise both the stack and the interval $[0,\atpfracinv_0(x^\circ)]$ are empty.  Suppose the invariant holds before the sell type $(t,\ell)$ is processed.  Since $\atpfracinv^s_{t,\ell}(x^\circ)=\atpfracinv^s_{t,\ell-1}(x^\circ)-\sellmarg_{t,\ell}(x^\circ)\geq 0$, the stack has at least $\sellmarg_{t,\ell}(x^\circ)$ total mass before this substep.  Thus the while loop is well-defined.  It removes the top $\sellmarg_{t,\ell}(x^\circ)$ units, records exactly the removed intervals as pieces, and leaves a partition of $[0,\atpfracinv^s_{t,\ell}(x^\circ)]$.  A buy type $(t,k)$ then pushes precisely the interval $[\atpfracinv^b_{t,k-1}(x^\circ),\atpfracinv^b_{t,k}(x^\circ)]$, extending the partition from $[0,\atpfracinv^b_{t,k-1}(x^\circ)]$ to $[0,\atpfracinv^b_{t,k}(x^\circ)]$.  This proves the invariant.

We now prove the three statements in the order they appear in the lemma.

\paragraph{Proof of \Cref{lem:type-stack-rematching}.\ref{item:type-stack-matching-i}.}
We first prove the equality of sell marginals.  Fix a real request $t\in[\horizon]$ and a type $\ell\in[K]$.  In \Cref{alg:type-stack-rematching}, when sell type $(t,\ell)$ is processed, the variable $\remmass$ is initialized to $\sellmarg_{t,\ell}(x^\circ)$.  Each iteration of the while loop increases some variable $x^*_{i,t,k,\ell}$ by the amount $\delta$ popped from the stack, and decreases $\remmass$ by the same amount.  Since the invariant shows that the loop is well-defined and terminates with $\remmass=0$, the total amount added to variables with sell endpoint $(t,\ell)$ is exactly $\sellmarg_{t,\ell}(x^\circ)$.  Hence
\[
    \sellmarg_{t,\ell}(x^*)
    =\sum_{i=0}^{t-1}\sum_{k=1}^{K}x^*_{i,t,k,\ell}
    =\sellmarg_{t,\ell}(x^\circ).
\]

We next prove the equality of buy marginals.  For the initial source, \Cref{alg:type-stack-rematching} pushes one block of size $\buymarg_0(x^\circ)$ with type $\bot$, and no block for any other initial type.  Since $\requestprob_{0,\bot}=1$ and all other initial types have probability zero, the initial constraints of \eqref{lp:finite-support-atp} imply $\buymarg_{0,k}(x^\circ)=0$ for every $k\neq\bot$.  For a real request $t\in[\horizon]$ and type $k\in[K]$, the algorithm pushes one block of size
\[
    \atpfracinv^b_{t,k}(x^\circ)-\atpfracinv^b_{t,k-1}(x^\circ)=\buymarg_{t,k}(x^\circ)
\]
if this quantity is positive, and pushes no block otherwise.  Since $\atpfracinv_\horizon(x^\circ)=0$, after the last request is processed the stack partitions the empty interval.  Therefore every unit in each pushed block is eventually popped and assigned to some later sell endpoint.  It follows that
\[
    \buymarg_{t,k}(x^*)
    =\sum_{j=t+1}^{\horizon}\sum_{\ell=1}^{K}x^*_{t,j,k,\ell}
    =\buymarg_{t,k}(x^\circ)
\]
for every real request $t$ and type $k$, and the same equality holds for every initial type $k\in[K]$.

We use these marginal equalities to check feasibility and optimality.  The request-type constraints and the initial-inventory constraint of \eqref{lp:finite-support-atp} are preserved because they only depend on the type-wise marginals.  For the capacity constraints, for every boundary immediately before request $t$, we have
\[
    \sum_{i=0}^{t-1}\sum_{j=t}^{\horizon}
    \sum_{k=1}^{K}\sum_{\ell=1}^{K}x^*_{i,j,k,\ell}
    =\buymarg_0(x^*)+
      \sum_{\tau=1}^{t-1}(\buymarg_\tau(x^*)-\sellmarg_\tau(x^*))
    =\atpfracinv_{t-1}(x^\circ)
    ~\leq~ \atpcap.
\]
Therefore $x^*$ is feasible.  Moreover, using the marginal form of the LP objective,
\[
    \lp(x^*)
    =\sum_{t=1}^{\horizon}\sum_{k=1}^{K}
        \sellmarg_{t,k}(x^*)\cdot\sellprice_t^k
     -\sum_{t=1}^{\horizon}\sum_{k=1}^{K}
        \buymarg_{t,k}(x^*)\cdot\buyprice_t^k
    =\lp(x^\circ).
\]
Since $x^\circ$ is optimal, $x^*$ is also optimal.  This proves \Cref{lem:type-stack-rematching}.\ref{item:type-stack-matching-i}.

\paragraph{Proof of \Cref{lem:type-stack-rematching}.\ref{item:type-stack-matching-ii}.}
Consider a piece $p=(i,k,j,\ell,r,\delta)\in\pieces$.  This piece is created exactly when sell type $(j,\ell)$ pops the interval $[r,r+\delta]$ from a block that was originally pushed by buy type $(i,k)$.  Hence the sell side of this piece removes precisely the layer $[r,r+\delta]$ from the fractional inventory, i.e., it decreases the inventory from $r+\delta$ to $r$.

The same interval is also part of the block pushed by buy type $(i,k)$.  If $i=0$, this block is the initial interval $[0,\buymarg_0(x^\circ)]$; if $i\in[\horizon]$, this block is $[\atpfracinv^b_{i,k-1}(x^\circ),\atpfracinv^b_{i,k}(x^\circ)]$.  By the marginal-preservation argument above, these intervals are the same as $[0,\buymarg_0]$ and $[\atpfracinv^b_{i,k-1},\atpfracinv^b_{i,k}]$ after the shorthand notation is introduced.  Thus the buy side of the same piece adds the layer $[r,r+\delta]$, i.e., it increases the inventory from $r$ to $r+\delta$.

The partition statements follow from the invariant and the marginal-preservation argument above.  During sell type $(j,\ell)$, the pieces popped from the stack partition $[\atpfracinv^s_{j,\ell},\atpfracinv^s_{j,\ell-1}]$.  On the buy side, every pushed block is eventually popped because the final stack is empty.  Therefore the pieces with a fixed real buy endpoint $(i,k)$ partition the block $[\atpfracinv^b_{i,k-1},\atpfracinv^b_{i,k}]$, while the pieces with initial buy endpoint $(0,\bot)$ partition $[0,\buymarg_0]$.  This proves \Cref{lem:type-stack-rematching}.\ref{item:type-stack-matching-ii}.

\paragraph{Proof of \Cref{lem:type-stack-rematching}.\ref{item:type-stack-matching-iii}.}
Suppose, for contradiction, that there exists a piece $(i,k,j,\ell,r,\delta)\in\pieces$ with $\sellprice_j^\ell-\buyprice_i^k<0$.  The case $i=0$ cannot occur because the only positive initial mass comes from the type $\bot$, for which $\buyprice_0^\bot=0$, and selling revenues are nonnegative.  Consider the solution obtained from $x^*$ by decreasing only $x^*_{i,j,k,\ell}$ by $\delta$.  The request-type constraints and the nonnegativity constraints remain feasible because we only decrease one variable by the amount of one of its pieces.  The capacity constraints also remain feasible, since every boundary-crossing sum can only decrease.  However, the objective value increases by $\delta\cdot(\buyprice_i^k-\sellprice_j^\ell)>0$, contradicting the optimality of $x^*$ from \Cref{lem:type-stack-rematching}.\ref{item:type-stack-matching-i}.  Therefore every positive piece has nonnegative profit, proving \Cref{lem:type-stack-rematching}.\ref{item:type-stack-matching-iii}.
\end{proof}

\paragraph{Rounding $x^*$ for general ATP instances.} Now, we give the online rounding algorithm for the general case. We start from defining some notations needed by the online rounding algorithm. Following the notations used in \Cref{subsec:large-ocrs}, we set
\[
    \eps=\sqrt{\frac{\log\atpinv}{\atpinv}},
    \qquad
    \ocrscompressfactor=1-2\eps,
    \qquad
    \ocrswindow=\eps\cdot\atpinv.
\]
Here, we note that the value of $\eps$ is defined using $\atpinv$, instead of $\atpcap$ used for the OCRS algorithm. Throughout the remaining of the subsection, we assume $\atpinv$ is sufficiently large, so that $\ocrscompressfactor^{1/3}\geq \nicefrac{1}{2}$ holds.

For every fractional inventory level $r\in[0,\atpcap]$, we define the corresponding compressed center as $\ocrscompressfactor\cdot r+\ocrswindow$. Then, every such center lies in $[\ocrswindow,\atpcap-\ocrswindow]$. The lower bound is easy to observe, and for the upper bound, we have
\[
    \ocrscompressfactor\cdot r+\ocrswindow
    ~\leq~ \ocrscompressfactor\cdot\atpcap+\ocrswindow
    =\atpcap-2\eps\cdot\atpcap+\eps\cdot\atpinv
    ~\leq~ \atpcap-\eps\cdot\atpinv
    =\atpcap-\ocrswindow .
\]

We next define the target inventory distributions we use in the rounding algorithm. We use the same distribution family as in \Cref{subsec:large-ocrs}, but we repeat the definition here because the value of $\eps$ is different, and therefore $\ocrscompressfactor$ is also different. We define the base distribution by
\[
    \ocrsbasedist(z):=\frac{1-\ocrscompressfactor^{1/3}}{1+\ocrscompressfactor^{1/3}}
    \cdot\left(\ocrscompressfactor^{1/3}\right)^{|z|},
    \qquad z\in\mathbb Z .
\]
This is the same base distribution as in \Cref{subsec:large-ocrs}, except that $\eps$ is defined using $\atpinv$ here. For a center $c\in\mathbb R$, we define $m(c)=\lfloor c\rfloor$ and $r(c)=c-m(c)$, and let $\ocrsrawdist_c(\largeinv)$ be the linearly interpolated discrete Laplace distribution centered at $c$:
\[
    \ocrsrawdist_c(\largeinv)
    :=(1-r(c))\ocrsbasedist(\largeinv-m(c))+r(c)\ocrsbasedist(\largeinv-m(c)-1),
    \qquad \largeinv\in\mathbb Z .
\]
Again, this is the same untruncated distribution as in \Cref{subsec:large-ocrs}, except that the parameter $\ocrscompressfactor$ is defined using the new value of $\eps$. We define $\atptargetdist_c$ by truncating $\ocrsrawdist_c$ to the feasible inventory set $\{0,1,\ldots,\atpcap\}$ in the same way as \Cref{subsec:large-ocrs}: all mass below $0$ is moved to $0$, and all mass above $\atpcap$ is moved to $\atpcap$. The only difference from \Cref{subsec:large-ocrs} is that here $\atpcap$ does not appear in the definition of $\eps$.
Let $\atptargetcdf_c(\largeinv):=\sum_{\largeinv'=0}^{\largeinv}\atptargetdist_c(\largeinv')$ be the CDF of $\atptargetdist_c$, with the convention $\atptargetcdf_c(\largeinv)=0$ for $\largeinv<0$ and $\atptargetcdf_c(\largeinv)=1$ for $\largeinv\geq\atpcap$. We also use
\[
    \atptargetmean(c):=\sum_{\largeinv=0}^{\atpcap}\largeinv\cdot\atptargetdist_c(\largeinv)
\]
to denote the mean of $\atptargetdist_c$.

For the fractional inventory path above, we define the compressed path and the corresponding target distributions as
\[
    \atpcompfracinv_t^-:=\ocrscompressfactor\cdot\atpfracinv_t^-+\ocrswindow,
    \qquad
    \atpcompfracinv_t:=\ocrscompressfactor\cdot\atpfracinv_t+\ocrswindow,
    \qquad
    \atptargetdist_t:=\atptargetdist_{\atpcompfracinv_t},
    \qquad
    \atptargetcdf_t:=\atptargetcdf_{\atpcompfracinv_t}.
\]
We also write $\atptargetcdf_t^-:=\atptargetcdf_{\atpcompfracinv_t^-}$. For the type-refined positions, we define
\[
    \atpcompfracinv^s_{t,k}:=\ocrscompressfactor\cdot\atpfracinv^s_{t,k}+\ocrswindow,
    \qquad
    \atpcompfracinv^b_{t,k}:=\ocrscompressfactor\cdot\atpfracinv^b_{t,k}+\ocrswindow.
\]
Next, we give the online rounding algorithm (\Cref{alg:type-large-atp-rounding}).  The algorithm uses the same target distributions as \Cref{alg:large-ocrs}, but it assigns a separate CDF movement to every realized type.  This is the type-refined analogue of the ``follow the predetermined distribution'' principle used in Section~\ref{subsec:large-ocrs}.

\begin{algorithm}[tbh]
\caption{\textsc{Type-Refined Large Capacity ATP Rounding}}
\label{alg:type-large-atp-rounding}
\KwIn{Refined solution $x^*$ given by \Cref{alg:type-stack-rematching}}
Sample the initial inventory $\largeinv_0$ from $\atptargetdist_0$; assume we have $\largeinv_0$ initial copies of item.\;
\For{$t=1,\ldots,\horizon$}{
    Observe the realized type $k\in[K]$.\;
    If $\requestprob_{t,k}=0$, mark the request as unused. Otherwise, mark the request as a sell with probability $\sellmarg_{t,k}/\requestprob_{t,k}$, as a buy with probability $\buymarg_{t,k}/\requestprob_{t,k}$, and as unused otherwise.\;
    \If{the request is marked as a sell}{
        If the current inventory level is $\largeinv\geq1$, sell with probability
        \[
            \frac{\atptargetcdf_{\atpcompfracinv^s_{t,k}}(\largeinv-1)-\atptargetcdf_{\atpcompfracinv^s_{t,k-1}}(\largeinv-1)}
            {\sellmarg_{t,k}\cdot \atptargetdist_{\atpcompfracinv_{t-1}}(\largeinv)}.
        \]\endgraf
        If the current inventory level is $0$, reject the sell.\;
    }
    \If{the request is marked as a buy}{
        If the current inventory level is $\largeinv\leq\atpcap-1$, buy with probability
        \[
            \frac{\atptargetcdf_{\atpcompfracinv^b_{t,k-1}}(\largeinv)-\atptargetcdf_{\atpcompfracinv^b_{t,k}}(\largeinv)}
            {\buymarg_{t,k}\cdot \atptargetdist_{\atpcompfracinv_{t-1}}(\largeinv)}.
        \]\endgraf
        If the current inventory level is $\atpcap$, reject the buy.\;
    }
}
If $\largeinv_0>\atpinv$, exclude the profit gained in the algorithm.\;
\end{algorithm}

\begin{Lemma}[Type-refined rounding invariant]
\label{lem:type-large-atp-rounding-invariant}
\Cref{alg:type-large-atp-rounding} is well-defined and, after time $t$, the inventory distribution is exactly $\atptargetdist_t$.  Moreover, for every $t\in[\horizon]$ and $k\in[K]$,
\[
    \Pr{\text{sell type }k\text{ at }t}
    =\atptargetmean(\atpcompfracinv^s_{t,k-1})-\atptargetmean(\atpcompfracinv^s_{t,k}),
\]
and
\[
    \Pr{\text{buy type }k\text{ at }t}
    =\atptargetmean(\atpcompfracinv^b_{t,k})-\atptargetmean(\atpcompfracinv^b_{t,k-1}).
\]
\end{Lemma}

The proof of \Cref{lem:type-large-atp-rounding-invariant} relies on \Cref{clm:large-ocrs-cdf-bound}, which is restated below for convenience. Although $\eps$ is now defined using $\atpinv$ and the target distributions $\atptargetdist_c$ are truncated to $\{0,1,\ldots,\atpcap\}$, the proof of \Cref{clm:large-ocrs-cdf-bound} does not use the particular formula $\eps=\sqrt{\log \ocrscap/\ocrscap}$.  Thus the \Cref{clm:large-ocrs-cdf-bound} still applies here.

\cdf*

Now, we prove \Cref{lem:type-large-atp-rounding-invariant}.

\begin{proof}[Proof of \Cref{lem:type-large-atp-rounding-invariant}]
Whenever a denominator is zero, the corresponding probability is interpreted as zero.  Under the invariant proved below, such a state is reached with probability zero.  The marking probabilities are valid because the type-wise request constraints of \eqref{lp:finite-support-atp} give $\sellmarg_{t,k}+\buymarg_{t,k}\leq \requestprob_{t,k}$.

We first show that the acceptance probabilities are at most one.  Consider a sell type $(t,k)$ and set $c=\atpcompfracinv^s_{t,k-1}$ and $d=\ocrscompressfactor\cdot\sellmarg_{t,k}$.  Then $\atpcompfracinv^s_{t,k}=c-d$, and the numerator in the sell probability is $\atptargetcdf_{c-d}(\largeinv-1)-\atptargetcdf_c(\largeinv-1)$.  By \Cref{clm:large-ocrs-cdf-bound}, it is at most $(d/\ocrscompressfactor^{1/3})\cdot\atptargetdist_c(\largeinv)$.  Moreover, $|c-\atpcompfracinv_{t-1}|\leq \ocrscompressfactor$, since the types before $k$ remove at most one unit of total fractional mass.  Thus the local comparison in \Cref{clm:large-ocrs-cdf-bound} gives
\[
    \atptargetdist_c(\largeinv)
    ~\leq~ \ocrscompressfactor^{-2/3}\cdot\atptargetdist_{\atpcompfracinv_{t-1}}(\largeinv).
\]
It follows that the numerator is at most $\sellmarg_{t,k}\cdot\atptargetdist_{\atpcompfracinv_{t-1}}(\largeinv)$.  The sell probability is nonnegative because shifting the center down only increases the relevant CDF.  Therefore the sell probability lies in $[0,1]$ whenever it is used.

Now consider the buy case.  Let $c=\atpcompfracinv^b_{t,k-1}$ and $d=\ocrscompressfactor\cdot\buymarg_{t,k}$.  Then $\atpcompfracinv^b_{t,k}=c+d$, and the numerator in the buy probability is $\atptargetcdf_c(\largeinv)-\atptargetcdf_{c+d}(\largeinv)$.  By \Cref{clm:large-ocrs-cdf-bound}, it is at most $(d/\ocrscompressfactor^{1/3})\cdot\atptargetdist_c(\largeinv)$.  Also $|c-\atpcompfracinv_{t-1}|\leq \ocrscompressfactor$, since the total sell mass and the buy mass of earlier types at request $t$ are at most one.  Applying the same local comparison gives that the numerator is at most $\buymarg_{t,k}\cdot\atptargetdist_{\atpcompfracinv_{t-1}}(\largeinv)$, and it is nonnegative.  Hence the buy probability also lies in $[0,1]$ whenever it is used.

We now prove the distributional invariant.  This is the same guiding principle as in \Cref{alg:large-ocrs}: the transition probabilities are chosen so that the inventory distribution follows the predetermined target distributions.  Assume the inventory distribution after time $t-1$ is $\atptargetdist_{t-1}$.  For every $\largeinv=0,1,\ldots,\atpcap-1$, the CDF after time $t$ is
\begin{align*}
\Pr{\largeinv_t\leq \largeinv}
&=\atptargetcdf_{t-1}(\largeinv)
+\sum_{k=1}^{K}\big(\atptargetcdf_{\atpcompfracinv^s_{t,k}}(\largeinv)-\atptargetcdf_{\atpcompfracinv^s_{t,k-1}}(\largeinv)\big)
 -\sum_{k=1}^{K}\big(\atptargetcdf_{\atpcompfracinv^b_{t,k-1}}(\largeinv)-\atptargetcdf_{\atpcompfracinv^b_{t,k}}(\largeinv)\big) \\
&=\atptargetcdf_t(\largeinv),
\end{align*}
where the sell sum telescopes from $\atpcompfracinv_{t-1}$ to $\atpcompfracinv_t^-$ and the buy sum telescopes from $\atpcompfracinv_t^-$ to $\atpcompfracinv_t$.  Hence the invariant holds.

Finally, the probability of selling type $k$ equals the expected decrease in inventory caused by that type's sell part, and the probability of buying type $k$ equals the expected increase in inventory caused by that type's buy part.  Using the standard identity that the expectation of a distribution on $\{0,1,\ldots,\atpcap\}$ is the sum of its upper tails, the corresponding CDF movements give exactly
\[
    \Pr{\text{sell type }k\text{ at }t}
    =\atptargetmean(\atpcompfracinv^s_{t,k-1})-\atptargetmean(\atpcompfracinv^s_{t,k})
\]
and
\[
    \Pr{\text{buy type }k\text{ at }t}
    =\atptargetmean(\atpcompfracinv^b_{t,k})-\atptargetmean(\atpcompfracinv^b_{t,k-1}). \qedhere
\]
\end{proof}

Next, we show that excluding the profit generated from the invalid initial inventory only causes a small loss.

\begin{Lemma}[Loss from invalid initializations]
\label{lem:type-large-atp-excluded}
Let (random variable) $\alg^+$ denote the profit gained in \Cref{alg:type-large-atp-rounding} before the final exclusion step, and let $\alg$ denote the profit after the exclusion step. The expected profit excluded by \Cref{alg:type-large-atp-rounding} satisfies
\[
    \E\!\left[\alg^+\cdot\one[\largeinv_0>\atpinv]\right]
    ~\leq~ 2\eps\cdot \lp(x^\circ).
\]
Consequently,
\[
    \E[\alg]~\geq~\E[\alg^+]-2\eps\cdot \lp(x^\circ).
\]
\end{Lemma}

We omit the proof of \Cref{lem:type-large-atp-excluded}, as it's identical to the proof of \Cref{lma:large-atp-excluded}: When the initial inventory becomes $\largeinv_0 > \atpinv$, the expected profit of \Cref{alg:type-large-atp-rounding} cannot be larger than the objective value of \eqref{lp:finite-support-atp} when the initial-inventory constraint is changed from $\buymarg_{0,k}(x)\leq\atpinv\cdot\requestprob_{0,k}$ to $\buymarg_{0,k}(x)\leq \largeinv_0\cdot\requestprob_{0,k}$, and the same LP scaling argument can show that this LP value is no more than $\nicefrac{\largeinv_0}{\atpinv} \cdot \lp(\prelpsol)$. Then, by using the same proof, we can show that
\[
\E\!\left[\alg^+\cdot\one[\largeinv_0>\atpinv]\right] ~\leq~ \E\!\left[\frac{\largeinv_0}{\atpinv}\cdot\one[\largeinv_0>\atpinv]\right] \cdot \lp(\prelpsol) ~\leq~ 2\eps \cdot \lp(\prelpsol).
\]

We now use the rounding invariant in \Cref{lem:type-large-atp-rounding-invariant} and \Cref{lem:type-large-atp-excluded} to prove \Cref{thm:finite-support-large-atp}. The proof will also use \Cref{clm:large-ocrs-mean-slope}, which is restated below for convenience. Although $\eps$ is now defined using $\atpinv$ and the target distributions $\atptargetdist_c$ are truncated to $\{0,1,\ldots,\atpcap\}$, the proof of \Cref{clm:large-ocrs-mean-slope} does not use the particular $\eps=\sqrt{\log \ocrscap/\ocrscap}$.  Thus the \Cref{clm:large-ocrs-mean-slope} still applies.

\slope*

\begin{proof}[Proof of \Cref{thm:finite-support-large-atp}]
Assume $\atpinv$ is sufficiently large.  Solve \eqref{lp:finite-support-atp} to obtain $x^\circ$, apply \Cref{alg:type-stack-rematching}, and then run \Cref{alg:type-large-atp-rounding}. When $\largeinv_0\leq\atpinv$, the assumed initial inventory can be implemented by keeping $\largeinv_0$ initial copies and discarding the remaining $\atpinv-\largeinv_0$ copies at zero revenue. When $\largeinv_0>\atpinv$, the implementable algorithm takes no real action, and the final step of \Cref{alg:type-large-atp-rounding} excludes the profit generated from this case. Therefore, it remains to show the performance of \Cref{alg:type-large-atp-rounding}.

Let $\alg^+$ be the profit of \Cref{alg:type-large-atp-rounding} before the final exclusion step. We will first show that
\[
    \E[\alg^+]
    ~\geq~ (1-3\eps)\cdot\lp(x^*)
    =(1-3\eps)\cdot\lp(x^\circ),
\]
where the equality uses \Cref{lem:type-stack-rematching}.\ref{item:type-stack-matching-i}. Then, after subtracting the excluded profit by \Cref{lem:type-large-atp-excluded}, we have
\[
\E[\alg] ~\geq~ (1 - 5\eps) \cdot \lp(x^\circ) ~=~ \left(1 - 5\sqrt{\frac{\log \atpinv}{\atpinv}}\right) \cdot \lp(x^\circ),
\]
which implies a $1-O(\sqrt{\log \atpinv/\atpinv})$ approximation since \eqref{lp:finite-support-atp} is a relaxation of the offline optimum by \Cref{lem:finite-support-atp-lp-relaxation}.

It remains to show that $\E[\alg^+]$ is at least $(1-3\eps)\cdot\lp(x^*)$. By \Cref{lem:type-large-atp-rounding-invariant}, the expected profit before the final exclusion step is
\begin{align*}
    \E[\alg^+]
    &=\sum_{t=1}^{\horizon}\sum_{\ell=1}^{K}\sellprice_t^\ell\cdot
        \big(\atptargetmean(\atpcompfracinv^s_{t,\ell-1})-\atptargetmean(\atpcompfracinv^s_{t,\ell})\big) \\
    &\quad -\sum_{t=1}^{\horizon}\sum_{k=1}^{K}\buyprice_t^k\cdot
        \big(\atptargetmean(\atpcompfracinv^b_{t,k})-\atptargetmean(\atpcompfracinv^b_{t,k-1})\big).
\end{align*}
Each sell-type interval $[\atpfracinv^s_{j,\ell},\atpfracinv^s_{j,\ell-1}]$ is partitioned by the pieces in $\pieces$ whose sell endpoint is $(j,\ell)$, and each buy-type interval $[\atpfracinv^b_{i,k-1},\atpfracinv^b_{i,k}]$ is partitioned by the pieces whose buy endpoint is $(i,k)$.  By \Cref{lem:type-stack-rematching}.\ref{item:type-stack-matching-ii}, these are the same pieces with the same inventory intervals.  Therefore the preceding display can be rewritten as
\[
    \E[\alg^+]
    =\sum_{(i,k,j,\ell,r,\delta)\in\pieces}
    (\sellprice_j^\ell-\buyprice_i^k)\cdot
    \big(\atptargetmean(\ocrscompressfactor\cdot(r+\delta)+\ocrswindow)
       -\atptargetmean(\ocrscompressfactor\cdot r+\ocrswindow)\big).
\]
By \Cref{clm:large-ocrs-mean-slope}, for every piece $(i,k,j,\ell,r,\delta)\in\pieces$,
\[
    \atptargetmean(\ocrscompressfactor\cdot(r+\delta)+\ocrswindow)
       -\atptargetmean(\ocrscompressfactor\cdot r+\ocrswindow)
    ~\geq~ (1-\eps)\cdot\ocrscompressfactor\cdot\delta
    ~\geq~ (1-3\eps)\cdot\delta,
\]
where the last inequality holds for sufficiently large $\atpinv$.  Since \Cref{lem:type-stack-rematching}.\ref{item:type-stack-matching-iii} guarantees that every coefficient $\sellprice_j^\ell-\buyprice_i^k$ is nonnegative,
\begin{align*}
    \E[\alg^+]
    &~\geq~ (1-3\eps)
    \sum_{(i,k,j,\ell,r,\delta)\in\pieces}
    (\sellprice_j^\ell-\buyprice_i^k)\cdot\delta \\
    &= (1-3\eps)\lp(x^*)
     = (1-3\eps)\lp(x^\circ),
\end{align*}
where the last equality follows from \Cref{lem:type-stack-rematching}.\ref{item:type-stack-matching-i}.  The finitely many smaller values of $\atpinv$ are absorbed into the big-$O$ notation, so the theorem follows.
\end{proof}

\section{One-sided ORCS Definitions}
\label{sec:one-sided}

(One-sided) online contention resolution scheme (OCRS) were defined by \cite{FSZ-SODA16}. In such an OCRS, there
is a finite ground set $\universe$ and a downward-closed family
$\F\subseteq 2^\universe$ of feasible subsets. (For simplicity, we let $\universe := \{1, \ldots, \numactions\}$, so that elements of $\universe$ are integers between $1$ and $\numactions$.) Let $P_\F\subseteq[0,1]^\numactions$ be
the convex hull of the characteristic vectors of sets in $\F$. Given a
vector $x\in P_\F$, let $A_x$ be a random set containing each element
$e\in \universe$ independently with probability $x_e$. The elements of $A_x$
are called the \emph{active} elements. The elements are then revealed
one by one in an online order.

The OCRS algorithm knows $\F$ and $P_\F$; it is given $x \in P_\F$ as
input, but does not know the order $\sigma$ in which the elements of $\universe$
(corresponding to coordinates of $x$) are revealed. At time $i$,
element $\sigma(i) \in \universe$ is revealed, the OCRS algorithm learns whether
it is active (i.e., if $\sigma(i) \in A_x$. If it is active, the
algorithm must irrevocably decide whether to accept it or reject
it. Let $S_x \sse A_x$ be the set of accepted (or ``selected'') items;
this set $S_x$ must always belong to $\F$.

We use the following marginal form of selectability: an OCRS is called
\emph{$\alpha$-selectable} if, for every input vector $x\in P_\F$ and
every element $e\in \universe$,
\[
    \pr[e\text{ is accepted}\mid e\text{ is active}]\geq \alpha,
\]
or equivalently $\pr[e\text{ is accepted}]\geq \alpha x_e$. We say
that the OCRS is  \emph{exactly $\alpha$-selectable}, if
the above inequalities hold with equality for every element.

The case of interest in this work is the uniform matroid of
rank-$\ocrscap$, where $\F :=\{S\subseteq \universe:|S|\leq \ocrscap\}$ and
hence $P_\F =\{x\in[0,1]^\universe:\sum_{e\in \universe}x_e\leq \ocrscap\}$. In this
case, the OCRS can be viewed as an online rounding scheme with
$\ocrscap$ units of capacity: each accepted active element consumes
one unit of capacity, and the algorithm may accept at most $\ocrscap$
elements in total.

\section{Missing Proofs} \label{sec:missing-proofs}
\label{sec:large-capacity-missing}

\subsection{Proof of \texorpdfstring{\Cref{lem:prelim-bernoulli-atp-lp-relaxation}}{Lemma \ref*{lem:prelim-bernoulli-atp-lp-relaxation}}}
\relaxa*
\begin{proof}
Fix any realization and any offline policy. Whenever the policy sells an item at time $j$, match this sale to the earlier time $i$ at which the item was acquired: either $i=0$ if the item is one of the initial copies, or $i\in[\horizon]$ if it was bought from an earlier request. Taking expectations over the realizations and the randomness of the policy gives variables $\matchvar_{i,j}$.

The request constraints hold because a real request $t$ is non-null with probability $\requestprob_t$, and when it is non-null the policy can take at most one of buy, sell, and skip. The initial-inventory constraint holds because there are only $\atpinv$ initial copies. The capacity constraints hold because, for every boundary immediately before request $t$, the quantity
\[
    \sum_{i<t}\sum_{j\geq t}\matchvar_{i,j}
\]
is the expected number of recorded items that were acquired before $t$ and will be sold at or after $t$. This number is at most the expected inventory held by the offline policy at that boundary, and hence is at most $\atpcap$.

Finally, the objective value of the constructed LP solution is the expected revenue of the recorded sales minus the expected cost of the recorded purchases. This is at least the expected profit of the offline policy, since any bought item that is never sold contributes a non-positive amount to the offline profit and is not recorded in the LP objective. Therefore the optimum of \eqref{lp:prelim-bernoulli-atp} upper bounds the expected offline optimum.
\end{proof}

\subsection{Proof of \texorpdfstring{\Cref{clm:large-ocrs-cdf-bound}}{Claim \ref*{clm:large-ocrs-cdf-bound}}}

\cdf*
\begin{proof}
For the first two statements, we prove the first inequality, and the second inequality is symmetric. We assume that $\ocrscap$ is sufficiently large. Then, we have $\eps\leq 1/4$, and $\ocrscompressfactor\in[1/2,1)$. This means that shifting the center by any $d\leq\ocrscompressfactor$ crosses at most one integer.

The nonnegativity follows because shifting the center to the left can only increase the CDF. Since $\largeinv-1\in\{0,\ldots,\ocrscap-1\}$, truncation does not change the value of the CDF at $\largeinv-1$: all mass below $0$ is still counted, and no mass above $\ocrscap$ is counted. Moreover $\ocrstargetdist_c(\largeinv)\geq \ocrsrawdist_c(\largeinv)$. Hence it suffices to prove the claim for the untruncated distributions.

We define $m=\lfloor c\rfloor$ and $r=c-m$. Then
\[
    \ocrsrawdist_c(\largeinv)=(1-r)\cdot\ocrsbasedist(\largeinv-m)+r\cdot\ocrsbasedist(\largeinv-m-1).
\]

We first consider the case when $d\leq r$. We have
\[
    \ocrsrawcdf_{c-d}(\largeinv-1)-\ocrsrawcdf_c(\largeinv-1)=d\cdot\ocrsbasedist(\largeinv-m-1).
\]
Since there must be $\frac{\ocrsbasedist(\largeinv-m)}{\ocrsbasedist(\largeinv-m-1)}\in\{\ocrscompressfactor^{1/3},\ocrscompressfactor^{-1/3}\}$, we have $\ocrsbasedist(\largeinv-m)
    \geq
    \ocrscompressfactor^{1/3}\cdot \ocrsbasedist(\largeinv-m-1).$ Then,
\[
    \ocrsrawdist_c(\largeinv)
    =(1-r)\cdot\ocrsbasedist(\largeinv-m)+r\cdot\ocrsbasedist(\largeinv-m-1)
    \geq
    \ocrscompressfactor^{1/3}\cdot\ocrsbasedist(\largeinv-m-1),
\]
which implies
\[
    \ocrsrawcdf_{c-d}(\largeinv-1)-\ocrsrawcdf_c(\largeinv-1)=d\cdot\ocrsbasedist(\largeinv-m-1)
    \leq
    \frac{d}{\ocrscompressfactor^{1/3}}\cdot\ocrsrawdist_c(\largeinv),
\]
and the first inequality holds.

The second case is $d>r$. In this case, we have
\[
    \ocrsrawcdf_{c-d}(\largeinv-1)-\ocrsrawcdf_c(\largeinv-1)
    =r\cdot\ocrsbasedist(\largeinv-m-1)+(d-r)\cdot\ocrsbasedist(\largeinv-m).
\]
If $\ocrsbasedist(\largeinv-m)=\ocrscompressfactor^{1/3}\cdot\ocrsbasedist(\largeinv-m-1)$, we have
\begin{align*}
    &d \cdot \ocrsrawdist_c(\largeinv) - \ocrscompressfactor^{1/3}\cdot \Big( \ocrsrawcdf_{c-d}(\largeinv-1)-\ocrsrawcdf_c(\largeinv-1)\Big) \\
    ~=~& d\cdot\Big((1-r)\cdot\ocrsbasedist(\largeinv-m)+r\cdot\ocrsbasedist(\largeinv-m-1)\Big) \\
    &- \ocrscompressfactor^{1/3}\cdot\Big(r\cdot\ocrsbasedist(\largeinv-m-1)+(d-r)\cdot\ocrsbasedist(\largeinv-m)\Big) \\
    ~=~& \Big(d\cdot\ocrscompressfactor^{1/3}+d\cdot r-\ocrscompressfactor^{1/3}\cdot r\Big)\cdot\ocrsbasedist(\largeinv-m-1) ~\geq~ 0,
\end{align*}
where the last inequality uses $d > r$. Therefore the first inequality holds.

Similarly, when $\ocrsbasedist(\largeinv-m)=\ocrsbasedist(\largeinv-m-1)/\ocrscompressfactor^{1/3}$, we have
\begin{align*}
    &d \cdot \ocrsrawdist_c(\largeinv) - \ocrscompressfactor^{1/3}\cdot \Big( \ocrsrawcdf_{c-d}(\largeinv-1)-\ocrsrawcdf_c(\largeinv-1)\Big) \\
    ~=~& d\cdot\Big((1-r)\cdot\ocrsbasedist(\largeinv-m)+r\cdot\ocrsbasedist(\largeinv-m-1)\Big) \\
    &- \ocrscompressfactor^{1/3}\cdot\Big(r\cdot\ocrsbasedist(\largeinv-m-1)+(d-r)\cdot\ocrsbasedist(\largeinv-m)\Big) \\
    ~=~& \frac{(1-\ocrscompressfactor^{1/3})\cdot
\Big(d+\ocrscompressfactor^{1/3}\cdot r-d\cdot r\Big)}{\ocrscompressfactor^{1/3}}\cdot\ocrsbasedist(\largeinv-m-1) ~\geq~ 0.
\end{align*}
Therefore, the first inequality holds in all cases.

For the final statement, we first prove the following bound for the untruncated distributions:
\begin{align}
        \ocrsrawdist_{c'}(\largeinv)
    \leq
    \ocrscompressfactor^{-2/3}\cdot\ocrsrawdist_c(\largeinv)
    \qquad \text{for every }\largeinv\in\mathbb{Z}. \label{eq:clm42-untruncated}
\end{align}

Fix any $\largeinv\in\mathbb{Z}$. We write $m=\lfloor c\rfloor, r=c-m, m'=\lfloor c'\rfloor, r'=c'-m'$. Since $\ocrsbasedist(\largeinv-m)$ and $\ocrsbasedist(\largeinv-m-1)$ are adjacent masses, there must be
\begin{align}
    \ocrsrawdist_c(\largeinv)
    &=(1-r)\cdot\ocrsbasedist(\largeinv-m)+r\cdot\ocrsbasedist(\largeinv-m-1) \notag\\
    &\geq \min\{\ocrsbasedist(\largeinv-m),\ocrsbasedist(\largeinv-m-1)\} \notag\\
    &\geq \ocrscompressfactor^{1/3}\cdot
    \max\{\ocrsbasedist(\largeinv-m),\ocrsbasedist(\largeinv-m-1)\}. \label{eq:clm42-tmp}
\end{align}
Moreover, since $|c-c'|\leq\ocrscompressfactor<1$, there must be $m'\in\{m-1,m,m+1\}$. If $m'=m$, we have
\begin{align*}
    \ocrsrawdist_{c'}(\largeinv)
    &=(1-r')\cdot\ocrsbasedist(\largeinv-m)+r'\cdot\ocrsbasedist(\largeinv-m-1) \\
    &\leq \max\{\ocrsbasedist(\largeinv-m),\ocrsbasedist(\largeinv-m-1)\}
    \leq \ocrscompressfactor^{-1/3}\cdot\ocrsrawdist_c(\largeinv)
    \leq \ocrscompressfactor^{-2/3}\cdot\ocrsrawdist_c(\largeinv),
\end{align*}
where the second inequality follows from \eqref{eq:clm42-tmp}. If $m'=m+1$, since $\ocrsbasedist(\largeinv-m-2)$ and $\ocrsbasedist(\largeinv-m-1)$ are adjacent masses, we have
\[
    \ocrsbasedist(\largeinv-m-2)
    \leq
    \ocrscompressfactor^{-1/3}\cdot\ocrsbasedist(\largeinv-m-1),
\]
and therefore
\[
    \ocrsrawdist_{c'}(\largeinv)
    =(1-r')\cdot\ocrsbasedist(\largeinv-m-1)+r'\cdot\ocrsbasedist(\largeinv-m-2)
    \leq \ocrscompressfactor^{-1/3}\cdot\ocrsbasedist(\largeinv-m-1)
    \leq \ocrscompressfactor^{-2/3}\cdot\ocrsrawdist_c(\largeinv),
\]
where the last inequality again follows from \eqref{eq:clm42-tmp}. We omit the case where $m'=m-1$, as it is symmetric to the case when $m'=m+1$. Therefore, \eqref{eq:clm42-untruncated} holds.

Now, we use \eqref{eq:clm42-untruncated} to prove the last statement for the truncated distributions. For
$1\leq\largeinv\leq\ocrscap-1$, truncation does not change the atom at $\largeinv$, so the inequality follows directly. At the two boundaries, summing \eqref{eq:clm42-untruncated} for values above $B$ or below $0$ gives
\begin{align*}
    \ocrstargetdist_{c'}(0)
    &=\sum_{z\leq 0}\ocrsrawdist_{c'}(z)
      \leq \ocrscompressfactor^{-2/3}\cdot\sum_{z\leq 0}\ocrsrawdist_c(z)
      =\ocrscompressfactor^{-2/3}\cdot\ocrstargetdist_c(0),\\
    \ocrstargetdist_{c'}(\ocrscap)
    &=\sum_{z\geq \ocrscap}\ocrsrawdist_{c'}(z)
      \leq \ocrscompressfactor^{-2/3}\cdot\sum_{z\geq \ocrscap}\ocrsrawdist_c(z)
      =\ocrscompressfactor^{-2/3}\cdot\ocrstargetdist_c(\ocrscap).
\end{align*}
Therefore, the last statement in \Cref{clm:large-ocrs-cdf-bound} holds.
\end{proof}

\subsection{Proof of \texorpdfstring{\Cref{clm:large-ocrs-mean-slope}}{Claim \ref*{clm:large-ocrs-mean-slope}}}

\slope*
\begin{proof}
Let $Z\sim\ocrsbasedist$. We first look at an interval between two consecutive integers. Fix an integer $m$ and let $c=m+r$ and $c+d=m+r+d$, where $r\in[0,1)$ and $0\le d\le 1-r$.  Before truncation, increasing the center from $c$ to $c+d$ moves, for each integer $z$, a probability mass of $d\cdot\ocrsbasedist(z)$ from $m+z$ to $m+1+z$.  After truncation to $\{0,1,\ldots,\ocrscap\}$, such a move increases the inventory by one exactly when $0\le m+z\le \ocrscap-1$, and increases it by zero otherwise.  Therefore
\[
    \ocrstargetmean(c+d)-\ocrstargetmean(c)
    =d\cdot \Pr{0\le m+Z\le \ocrscap-1}.
\]
For centers in $[\ocrswindow-1,\ocrscap-\ocrswindow+1]$, the two tails that leave the feasible interval have distance at least $\ocrswindow-2$ from the center. Also, for any integer $h\geq0$, by the property of distribution $\ocrsbasedist$, we have
\[
    \Pr{Z\geq h}\leq \exp(-(1-\ocrscompressfactor^{1/3})\cdot h),
    \quad \text{and} \quad
    \Pr{Z\leq -h}\leq \exp(-(1-\ocrscompressfactor^{1/3})\cdot h).
\]
Moreover, since $1-\ocrscompressfactor^{1/3}\geq (1-\ocrscompressfactor)/3=2\eps/3$, this implies
\begin{align*}
    \Pr{0\le m+Z\le \ocrscap-1}
    &\geq 1-2\exp(-(1-\ocrscompressfactor^{1/3})\cdot(\ocrswindow-2))\\
    &\geq 1-2\exp\left(-\frac{2\eps}{3}\cdot(\ocrswindow-2)\right).
\end{align*}
Since $\ocrswindow=\eps\cdot\ocrscap$, the final term is at most $\eps$ when $\ocrscap$ is sufficiently large. Thus $\ocrstargetmean(c+d)-\ocrstargetmean(c)\ge (1-\eps)\cdot d$ whenever $c$ and $c+d$ lie between the same two consecutive integers. Applying the inequality to the case where $c$ and $c'$ fall between two consecutive integers, and otherwise splitting the interval from $c$ to $c'$ at integer points proves the claim.
\end{proof}

\subsection{Proof of \texorpdfstring{\Cref{lem:stack-rematching}}{Lemma \ref*{lem:stack-rematching}}}

\rematching*

\begin{proof}
We first record the stack invariant that will be used throughout the proof. After the sell part of request $t$ is processed, the stack consists exactly of the currently unmatched fractional inventory layers, and these layers partition the interval $[0,\atpfracinv_t^-(\prelpsol)]$. After the buy part of request $t$ is processed, the stack partitions $[0,\atpfracinv_t(\prelpsol)]$. Moreover, from bottom to top, the blocks in the stack are ordered by their buy indices. Finally, during the sell part of request $t$, the intervals that are popped from the stack partition the interval $[\atpfracinv_t^-(\prelpsol),\atpfracinv_{t-1}(\prelpsol)]$.

We prove the invariant by induction. For $t=0$, if $\buymarg_0(\prelpsol)>0$ the stack contains the block $[0,\buymarg_0(\prelpsol)]=[0,\atpfracinv_0(\prelpsol)]$, and otherwise both the stack and the interval $[0,\atpfracinv_0(\prelpsol)]$ are empty. Now assume the invariant holds after processing request $t-1$. Since $\atpfracinv_t^-(\prelpsol)=\atpfracinv_{t-1}(\prelpsol)-\sellmarg_t(\prelpsol)\geq 0$, the stack has at least $\sellmarg_t(\prelpsol)$ total mass before the sell part of $t$ is processed. Thus the while loop is well-defined. It removes the top $\sellmarg_t(\prelpsol)$ units, records exactly the removed intervals, and leaves a partition of $[0,\atpfracinv_t^-(\prelpsol)]$. This operation only pops from the top, so the order of the remaining blocks is preserved. Then, if $\buymarg_t(\prelpsol)>0$, pushing the block $[\atpfracinv_t^-(\prelpsol),\atpfracinv_t(\prelpsol)]$ extends the partition from $[0,\atpfracinv_t^-(\prelpsol)]$ to $[0,\atpfracinv_t(\prelpsol)]$ by adding the most recent buy index on top. This proves the invariant.

We now prove the three statements in \Cref{lem:stack-rematching}.

\paragraph{Proof of \Cref{lem:stack-rematching}.\ref{item:stack-matching-i}.}
The invariant implies that every sell request $t$ pops exactly $\sellmarg_t(\prelpsol)$ total mass from the stack, and every block of size $\buymarg_t(\prelpsol)$ pushed at a buy index $t$ is eventually popped. The latter follows because $\atpfracinv_\horizon(\prelpsol)=0$, so after the last request is processed the stack partitions the empty interval. Thus the output $x^*$ has the same buy and sell marginals as the input solution $\prelpsol$. More explicitly, for every request $t\in[\horizon]$, the variable $\remmass$ is initialized to $\sellmarg_t(\prelpsol)$, and each iteration of the while loop increases $x^*_{i,t}$ by the amount $\delta$ popped from the stack and decreases $\remmass$ by the same amount. Since the invariant shows that the loop is well-defined and terminates with $\remmass=0$, we have
\[
    \sellmarg_t(x^*)=
    \sum_{i<t}x^*_{i,t}=\sellmarg_t(\prelpsol).
\]
For the buy marginals, for the initial index $0$, \Cref{alg:stack-rematching} pushes one block of size $\buymarg_0(\prelpsol)$. For a real index $t\in[\horizon]$, the algorithm pushes one block of size $\atpfracinv_t(\prelpsol)-\atpfracinv_t^-(\prelpsol)=\buymarg_t(\prelpsol)$ if $\buymarg_t(\prelpsol)>0$, and pushes no block if $\buymarg_t(\prelpsol)=0$. Since the final stack is empty, every unit in each pushed block is eventually popped and assigned to some later sell endpoint. Therefore, for every $t\in[\horizon]\cup\{0\}$,
\[
    \buymarg_t(x^*)=
    \sum_{j>t}x^*_{t,j}=\buymarg_t(\prelpsol).
\]
It follows that $\atpfracinv_t=\atpfracinv_t(x^*)=\atpfracinv_t(\prelpsol)$ and $\atpfracinv_t^-=\atpfracinv_t^-(x^*)=\atpfracinv_t^-(\prelpsol)$ for every $t$.

We use these marginal equalities to check feasibility and optimality. The request constraints and the initial-inventory constraint of \eqref{lp:prelim-bernoulli-atp} are preserved because they only depend on $\buymarg_t(\cdot)$ and $\sellmarg_t(\cdot)$. For the capacity constraints, for every boundary immediately before request $t$, we have
\[
    \sum_{i<t}\sum_{j\geq t}x^*_{i,j}
    =\buymarg_0(x^*)+
    \sum_{\tau=1}^{t-1}\big(\buymarg_\tau(x^*)-\sellmarg_\tau(x^*)\big)
    =\atpfracinv_{t-1}(\prelpsol)
    ~\leq~ \atpcap .
\]
Therefore $x^*$ is feasible. Moreover, using the marginal form of the LP objective from \S\ref{par:bernoulli-atp-lp},
\[
    \lp(x^*)
    =\sum_{t=1}^{\horizon}\sellmarg_t(x^*)\cdot\sellprice_t
    -\sum_{t=1}^{\horizon}\buymarg_t(x^*)\cdot\buyprice_t
    =\sum_{t=1}^{\horizon}\sellmarg_t(\prelpsol)\cdot\sellprice_t
    -\sum_{t=1}^{\horizon}\buymarg_t(\prelpsol)\cdot\buyprice_t
    =\lp(\prelpsol).
\]
Since $\prelpsol$ is optimal, $x^*$ is also optimal. This proves \Cref{lem:stack-rematching}.\ref{item:stack-matching-i}.

\paragraph{Proof of \Cref{lem:stack-rematching}.\ref{item:stack-matching-ii}.}
Consider a positive entry $x^*_{i,j}>0$. Since each buy index is pushed onto the stack only once, \Cref{alg:stack-rematching} removes at most one interval for the pair $(i,j)$. When the sell at $j$ is processed, it removes this interval from the block whose buy index is $i$; write the interval as $[\layerlevel,\layerlevel+x^*_{i,j}]$.

First look at the sell side. Immediately before the sell part of request $j$, the stack partitions $[0,\atpfracinv_{j-1}]$. The sell removes the top $\sellmarg_j$ mass, and the removed intervals partition $[\atpfracinv_j^-,\atpfracinv_{j-1}]$. Since the stack is ordered from bottom to top by buy indices, the interval removed from buy index $i$ is exactly the subinterval $[\atpfracinv_j(i),\atpfracinv_j(i+1)]$.
Therefore, we have $[\layerlevel,\layerlevel+x^*_{i,j}]
    =[\atpfracinv_j(i),\atpfracinv_j(i+1)]$.

Now look at the buy side. When a real buy index $i\in[\horizon]$ is processed, the block pushed for this buy is $[\atpfracinv_i^-,\atpfracinv_i]$. For the initial index $i=0$, the initial block is $[0,\atpfracinv_0]$. In either case, future sells pop this block from top to bottom. Therefore, for this fixed buy index $i$, earlier sell indices receive higher layers and later sell indices receive lower layers. By the definition of $\atpfracinv_i(j)$, the layer of buy $i$ that is sold at $j$ is exactly $ [\atpfracinv_i(j+1),\atpfracinv_i(j)]$.
Since this is the same stack interval, we also have
\[
    [\layerlevel,\layerlevel+x^*_{i,j}]
    =[\atpfracinv_i(j+1),\atpfracinv_i(j)].
\]
Combining the two displays gives $\atpfracinv_i(j)=\atpfracinv_j(i+1)$ and $\atpfracinv_i(j+1)=\atpfracinv_j(i)$. Furthermore, since two intervals have length $x^*_{i,j}$, we have
\[
    \atpfracinv_i(j)-\atpfracinv_i(j+1)
    =\atpfracinv_j(i+1)-\atpfracinv_j(i)
    =x^*_{i,j}.
\]

\paragraph{Proof of \Cref{lem:stack-rematching}.\ref{item:stack-matching-iii}.}
Suppose, for contradiction, that there exists $i<j$ with $x^*_{i,j}>0$ and $\sellprice_j-\buyprice_i<0$. The case $i=0$ cannot occur because $\buyprice_0=0$ and $\sellprice_j\geq 0$, so assume $i\in[\horizon]$. Consider the solution obtained from $x^*$ by decreasing only $x^*_{i,j}$ to zero. The request constraints and the nonnegativity constraints remain feasible because we only decrease one variable. The capacity constraints also remain feasible, since every boundary-crossing sum can only decrease. However, the objective value increases by $x^*_{i,j}\cdot(\buyprice_i-\sellprice_j)>0$, contradicting the optimality of $x^*$ from \Cref{lem:stack-rematching}.\ref{item:stack-matching-i}. Therefore every positive pair has $\sellprice_j-\buyprice_i\geq 0$, proving \Cref{lem:stack-rematching}.\ref{item:stack-matching-iii}.
\end{proof}
\subsection{Proof of \texorpdfstring{\Cref{lem:large-atp-rounding-invariant}}{Lemma \ref*{lem:large-atp-rounding-invariant}}}

\invariant*

\begin{proof}[Proof of \Cref{lem:large-atp-rounding-invariant}]
Whenever a denominator in \Cref{alg:large-atp-rounding} is zero, the corresponding probability is interpreted as zero. Under the invariant proved below, such a state is reached with probability zero. If $\requestprob_t=0$, then the LP constraint forces $\sellmarg_t=\buymarg_t=0$. Otherwise, whenever $\sellmarg_t>0$ or $\buymarg_t>0$, the probabilities $\sellmarg_t/\requestprob_t$ and $\buymarg_t/\requestprob_t$ are well-defined by the per-request constraints of \eqref{lp:prelim-bernoulli-atp}.

We next verify that the acceptance probabilities lie in $[0,1]$. For the sell probability, since $\atpcompfracinv_t^- = \atpcompfracinv_{t-1}-\ocrscompressfactor\cdot\sellmarg_t$,
applying \Cref{clm:large-ocrs-cdf-bound}\footnote{Although $\eps$ is now defined using $\atpinv$ and the target distributions $\atptargetdist_c$ are truncated to $\{0,1,\ldots,\atpcap\}$, the proof of \Cref{clm:large-ocrs-cdf-bound} does not use the particular formula $\eps=\sqrt{\log \ocrscap/\ocrscap}$. It only uses the same discrete Laplace construction with parameter $\ocrscompressfactor^{1/3}$ and the fact that the center is away from the two boundaries by $\ocrswindow$. Thus the claim applies here with $\ocrscap$ replaced by $\atpcap$.} gives that for every $\largeinv=1,\ldots,\atpcap$, we have
\[
    0~\leq~\atptargetcdf_t^-(\largeinv-1)-\atptargetcdf_{t-1}(\largeinv-1)
    ~\leq~ \ocrscompressfactor^{2/3}\cdot\sellmarg_t\cdot\atptargetdist_{t-1}(\largeinv)
    ~\leq~ \sellmarg_t\cdot\atptargetdist_{t-1}(\largeinv).
\]
For the buy probability, since $\atpcompfracinv_t = \atpcompfracinv_t^-+\ocrscompressfactor\cdot\buymarg_t$, applying \Cref{clm:large-ocrs-cdf-bound} gives
\[
    0~\leq~\atptargetcdf_t^-(\largeinv)-\atptargetcdf_t(\largeinv)
    ~\leq~ \ocrscompressfactor^{2/3}\cdot\buymarg_t\cdot\atptargetdist_{\atpcompfracinv_t^-}(\largeinv).
\]
Moreover, note that $|\atpcompfracinv_t^- - \atpcompfracinv_{t-1}|\leq\ocrscompressfactor$. Therefore, the last statement in \Cref{clm:large-ocrs-cdf-bound} implies
\[
    \atptargetdist_{\atpcompfracinv_t^-}(\largeinv) ~\leq~ \ocrscompressfactor^{-2/3}\cdot\atptargetdist_{t-1}(\largeinv),
\]
which further gives
\[
    0~\leq~ \atptargetcdf_t^-(\largeinv)-\atptargetcdf_t(\largeinv)
    ~\leq~ \buymarg_t\cdot\atptargetdist_{t-1}(\largeinv)
\]
for every $\largeinv=0,\ldots,\atpcap-1$. Therefore, all acceptance probabilities in \Cref{alg:large-atp-rounding} are feasible.

We now prove the distributional invariant. The initialization gives the base case. Suppose the claim holds after time $t-1$. For every $\largeinv=0,1,\ldots,\atpcap-1$, we have
\begin{align*}
\Pr{\largeinv_t\leq \largeinv}
&=\atptargetcdf_{t-1}(\largeinv)
 +\atptargetdist_{t-1}(\largeinv+1)\cdot\sellmarg_t\cdot
 \frac{\atptargetcdf_t^-(\largeinv)-\atptargetcdf_{t-1}(\largeinv)}{\sellmarg_t\cdot \atptargetdist_{t-1}(\largeinv+1)}
 -\atptargetdist_{t-1}(\largeinv)\cdot\buymarg_t\cdot
 \frac{\atptargetcdf_t^-(\largeinv)-\atptargetcdf_t(\largeinv)}{\buymarg_t\cdot \atptargetdist_{t-1}(\largeinv)}\\
&=\atptargetcdf_t(\largeinv).
\end{align*}
Therefore, the invariant holds for every $t$.

Finally, the sell probability is the expected decrease in inventory caused by the sell part of step $t$, and the buy probability is the expected increase in inventory caused by the buy part of step $t$. This gives
\[
    \Pr{\text{sell at }t}=\atptargetmean(\atpcompfracinv_{t-1})-\atptargetmean(\atpcompfracinv_t^-),
    \qquad
    \Pr{\text{buy at }t}=\atptargetmean(\atpcompfracinv_t)-\atptargetmean(\atpcompfracinv_t^-). \qedhere
\]
\end{proof}

\subsection{Proof of \texorpdfstring{\Cref{clm:laplace-tail}}{Claim \ref*{clm:laplace-tail}}}

\tail*

\begin{proof}
    Note that
\begin{align}
\E\!\left[\largeinv_0\cdot\one[\largeinv_0>\atpinv]\right] ~&=~\E\!\left[(\largeinv_0 - \atpinv)\cdot\one[\largeinv_0>\atpinv]\right] + \atpinv \cdot \Pr{\largeinv_0>\atpinv} \notag \\
    ~&=~ \E[(\largeinv_0 - \atpinv)^+] + \atpinv \cdot \Pr{\largeinv_0>\atpinv}. \label{eq:large-ocrs-tmp}
\end{align}

Therefore, it remains to bound $\E[(\largeinv_0 - \atpinv)^+]$ and $\Pr{\largeinv_0>\atpinv}$ .

Recall that $\atpcompfracinv_0$ is the center of the initial inventory distribution of \Cref{alg:large-ocrs} satisfying
\[
\atpcompfracinv_0 ~=~ \ocrscompressfactor \cdot \atpfracinv_0 + \ocrswindow ~\leq~ \ocrscompressfactor \cdot \atpinv + \ocrswindow ~=~ \atpinv - \ocrswindow.
\]
Let $Y$ be a random variable following the untruncated distribution $\ocrsrawdist_{\atpcompfracinv_0}$. As  truncation only moves mass toward the interval $[0,\atpcap]$, there must be
\[
    \Pr{\largeinv_0>\atpinv}~\leq~\Pr{Y>\atpinv},
    \quad \text{and} \quad
    \E\big[(\largeinv_0-\atpinv)^+\big]~\leq~\E\big[(Y-\atpinv)^+\big].
\]
 We rewrite $\atpcompfracinv_0=m+r$, where
$m=\lfloor \atpcompfracinv_0\rfloor$ and $r\in[0,1)$, and let $Z$ be a random variable with the base distribution
$\phi$. Equivalently, $Y$ can be generated by first drawing $Z\sim\phi$, and then setting
$Y=m+Z$ with probability $1-r$ and $Y=m+1+Z$ with probability $r$. We set
$a:=\atpinv-m$. Since $\atpcompfracinv_0=m+r\leq \atpinv-\ocrswindow$, we have
\[
    a=\atpinv-m=\atpinv-\atpcompfracinv_0+r ~\geq~ \ocrswindow.
\]
By the definition of the discrete Laplace distribution, for every integer $h\geq 0$, the right tail of $Z$ satisfies
\[
    \Pr{Z\geq h}
    =
    \sum_{z=h}^{\infty}
    \frac{1-\ocrscompressfactor^{1/3}}{1+\ocrscompressfactor^{1/3}}
    \cdot
    \left(\ocrscompressfactor^{1/3}\right)^z
    =
    \frac{\left(\ocrscompressfactor^{1/3}\right)^h}
    {1+\ocrscompressfactor^{1/3}} ~\leq~ \ocrscompressfactor^{h/3}.
\]
Therefore, we have
\begin{align*}
    \Pr{Y>\atpinv} &~=~
    (1-r)\cdot \Pr{Z\geq a+1} + r\cdot \Pr{Z\geq a} \\
    &~\leq~ \Pr{Z \geq a} ~\leq~ \ocrscompressfactor^{a/3} ~\leq~ \ocrscompressfactor^{\ocrswindow/3}.
\end{align*}
Similarly, for every integer $h \geq 0$, we have
\[
    \E[(Z - h)^+] ~=~ \sum_{z = h + 1}^{\infty} (z - h) \cdot \frac{1 - \ocrscompressfactor^{1/3}}{1 + \ocrscompressfactor^{1/3}}\cdot \left(\ocrscompressfactor^{1/3}\right)^z~\leq~ \sum_{z = h + 1}^{\infty} (z - h) \cdot \left(\ocrscompressfactor^{1/3}\right)^z ~=~ \frac{\ocrscompressfactor^{(h + 1)/3}}{(1 - \ocrscompressfactor^{1/3})^2}.
\]
 Then, we have
\begin{align*}
    \E\big[(Y-\atpinv)^+\big] &~=~ (1-r)\cdot \E\big[(Z-a)^+\big]+r\cdot \E\big[(Z-a+1)^+\big] \\
    &~\leq~ \E\big[(Z - a + 1)^+\big] ~\leq~ \frac{\ocrscompressfactor^{a/3}}{(1 - \ocrscompressfactor^{1/3})^2} ~\leq~ \frac{\ocrscompressfactor^{\ocrswindow/3}}{(1 - \ocrscompressfactor^{1/3})^2}.
\end{align*}
Note that when $\eps\leq 1/2$, which holds when $\atpinv$ is large enough, we have
\[
    1-\ocrscompressfactor^{1/3}
    =
    1-(1-2\eps)^{1/3}
    ~\geq~
    \frac{2\eps}{3},
\]
where we used $(1-x)^{1/3}\leq 1-x/3$ for $x\in[0,1]$. Applying to the above inequality gives
\[
\E\big[(Y-\atpinv)^+\big] ~\leq~ \frac{9\ocrscompressfactor^{\ocrswindow/3}}{4\eps^2}.
\]
Now we apply the bounds for $\Pr{Y>\atpinv}$ $\E\big[(Y-\atpinv)^+\big]$ to \eqref{eq:large-ocrs-tmp}. Recall that $\eps = \sqrt{\log \atpinv/\atpinv}$. Therefore, we have
\begin{align}
\E\!\left[\largeinv_0\cdot\one[\largeinv_0>\atpinv]\right]  ~\leq~ \atpinv \cdot \frac{9\ocrscompressfactor^{\ocrswindow/3}}{4\log \atpinv} + \atpinv \cdot \ocrscompressfactor^{\ocrswindow/3} ~\leq~ 2\atpinv \cdot  \ocrscompressfactor^{\ocrswindow/3}, \label{eq:large-ocrs-tmp2}
\end{align}
where the last inequality holds when $\atpinv$ is sufficiently large.

It remains to bound $\ocrscompressfactor^{\ocrswindow/3}$. We have,
\[
    \ocrscompressfactor^{\ocrswindow/3}
    ~\leq~
    \exp\!\left(-\left(1-\ocrscompressfactor^{1/3}\right)\cdot \ocrswindow\right)
    ~\leq~
    \exp\!\left(-\frac{2}{3}\eps\cdot \ocrswindow\right)
    =
    \exp\!\left(-\frac{2}{3}\eps^2\cdot \atpinv\right)
    =
    \atpinv^{-2/3} ~\leq~ \eps,
\]
where the last inequality holds when $\atpinv$ is sufficiently large. Applying the above inequality to \eqref{eq:large-ocrs-tmp2} finishes the proof.
\end{proof}


\begin{thebibliography}{FMMR25}

\bibitem[ABLV25]{azar2025competitive}
Yossi Azar, Niv Buchbinder, Roie Levin, and Or~Vardi.
\newblock Competitive bundle trading.
\newblock {\em arXiv preprint arXiv:2507.23047}, 2025.

\bibitem[ABLV26]{azar2026trading}
Yossi Azar, Niv Buchbinder, Roie Levin, and Or~Vardi.
\newblock Trading prophets with initial capital.
\newblock In {\em 2026 SIAM Symposium on Simplicity in Algorithms (SOSA)},
  pages 81--90. SIAM, 2026.

\bibitem[AGM18]{adamczyk2018improved}
Marek Adamczyk, Fabrizio Grandoni, and Arindam Mukherjee.
\newblock Improved analysis of the greedy algorithm for stochastic matching.
\newblock In {\em Proceedings of the 26th Annual European Symposium on
  Algorithms (ESA)}, 2018.

\bibitem[AGWZ26]{asymmetric-trading-prophets}
Gagan Aggarwal, Anupam Gupta, Yifan Wang, and Mingfei Zhao.
\newblock Asymmetric trading prophets, 2026.

\bibitem[Ala14]{alaei2014bayesian}
Saeed Alaei.
\newblock Bayesian combinatorial auctions: Expanding single buyer mechanisms to
  many buyers.
\newblock {\em SIAM Journal on Computing}, 43(2):930--972, 2014.

\bibitem[ANN26]{ANN-EC26}
Mohammad~Reza Aminian, Rad Niazadeh, and Pranav Nuti.
\newblock Stationary online contention resolution schemes, 2026.

\bibitem[CCD{\etalchar{+}}23]{CCDHOS-EC23}
Jos{\'{e}} Correa, Andr{\'{e}}s Cristi, Paul Duetting, MohammadTaghi
  Hajiaghayi, Jan Olkowski, and Kevin Schewior.
\newblock Trading prophets.
\newblock In Kevin Leyton{-}Brown, Jason~D. Hartline, and Larry Samuelson,
  editors, {\em Proceedings of the 24th {ACM} Conference on Economics and
  Computation, {EC} 2023, London, United Kingdom, July 9-12, 2023}, pages
  490--510. {ACM}, 2023.

\bibitem[CFH{\etalchar{+}}17]{CFHOV-EC17}
Jos{\'{e}} Correa, Patricio Foncea, Ruben Hoeksma, Tim Oosterwijk, and Tjark
  Vredeveld.
\newblock Posted price mechanisms for a random stream of customers.
\newblock In Constantinos Daskalakis, Moshe Babaioff, and Herv{\'{e}} Moulin,
  editors, {\em Proceedings of the 2017 {ACM} Conference on Economics and
  Computation, {EC} '17, Cambridge, MA, USA, June 26-30, 2017}, pages 169--186.
  {ACM}, 2017.

\bibitem[CGLW21]{CaragiannisGLW21}
Ioannis Caragiannis, Nick Gravin, Pinyan Lu, and Zihe Wang.
\newblock Relaxing the independence assumption in sequential posted pricing,
  prophet inequality, and random bipartite matching.
\newblock In Michal Feldman, Hu~Fu, and Inbal Talgam{-}Cohen, editors, {\em Web
  and Internet Economics - 17th International Conference, {WINE} 2021, Potsdam,
  Germany, December 14-17, 2021, Proceedings}, volume 13112 of {\em Lecture
  Notes in Computer Science}, pages 131--148. Springer, 2021.

\bibitem[CL21]{ChekuriL21}
Chandra Chekuri and Vasilis Livanos.
\newblock On submodular prophet inequalities and correlation gap.
\newblock In Ioannis Caragiannis and Kristoffer~Arnsfelt Hansen, editors, {\em
  Algorithmic Game Theory - 14th International Symposium, {SAGT} 2021, Aarhus,
  Denmark, September 21-24, 2021, Proceedings}, volume 12885 of {\em Lecture
  Notes in Computer Science}, page 410. Springer, 2021.

\bibitem[CVZ14]{ChekuriVZ14}
Chandra Chekuri, Jan Vondr{\'{a}}k, and Rico Zenklusen.
\newblock Submodular function maximization via the multilinear relaxation and
  contention resolution schemes.
\newblock {\em {SIAM} J. Comput.}, 43(6):1831--1879, 2014.

\bibitem[DKP24]{DughmiKP24}
Shaddin Dughmi, Yusuf~Hakan Kalayci, and Neel Patel.
\newblock Limitations of stochastic selection problems with pairwise
  independent priors.
\newblock In Bojan Mohar, Igor Shinkar, and Ryan O'Donnell, editors, {\em
  Proceedings of the 56th Annual {ACM} Symposium on Theory of Computing, {STOC}
  2024, Vancouver, BC, Canada, June 24-28, 2024}, pages 479--490. {ACM}, 2024.

\bibitem[EFGT20]{DBLP:conf/sigecom/EzraFGT20}
Tomer Ezra, Michal Feldman, Nick Gravin, and Zhihao~Gavin Tang.
\newblock Online stochastic max-weight matching: Prophet inequality for vertex
  and edge arrival models.
\newblock In P{\'{e}}ter Bir{\'{o}}, Jason~D. Hartline, Michael Ostrovsky, and
  Ariel~D. Procaccia, editors, {\em {EC} '20: The 21st {ACM} Conference on
  Economics and Computation, Virtual Event, Hungary, July 13-17, 2020}, pages
  769--787. {ACM}, 2020.

\bibitem[FMMR25]{FeldmanMMR25}
Michal Feldman, Simon Mauras, Divyarthi Mohan, and Rebecca Reiffenh{\"{a}}user.
\newblock Online combinatorial allocation with interdependent values.
\newblock In Itai Ashlagi and Aaron Roth, editors, {\em Proceedings of the 26th
  {ACM} Conference on Economics and Computation, {EC} 2025, Stanford
  University, Stanford, CA, USA, July 7-10, 2025}, pages 189--205. {ACM}, 2025.

\bibitem[FSZ16]{FSZ-SODA16}
Moran Feldman, Ola Svensson, and Rico Zenklusen.
\newblock Online contention resolution schemes.
\newblock In {\em Proceedings of the Twenty-Seventh Annual {ACM-SIAM} Symposium
  on Discrete Algorithms, {SODA} 2016, Arlington, VA, USA, January 10-12,
  2016}, pages 1014--1033, 2016.

\bibitem[GHKL24]{gupta2024pairwise}
Anupam Gupta, Jinqiao Hu, Gregory Kehne, and Roie Levin.
\newblock Pairwise-independent contention resolution.
\newblock In {\em Integer Programming and Combinatorial Optimization (IPCO)},
  pages 196--209. Springer, 2024.

\bibitem[ISW20]{immorlica2020prophet}
Nicole Immorlica, Sahil Singla, and Bo~Waggoner.
\newblock Prophet inequalities with linear correlations and augmentations.
\newblock In {\em Proceedings of the 21st ACM Conference on Economics and
  Computation}, pages 159--185, 2020.

\bibitem[LPS24]{LivanosP024}
Vasilis Livanos, Kalen Patton, and Sahil Singla.
\newblock Improved mechanisms and prophet inequalities for graphical
  dependencies.
\newblock In Dirk Bergemann, Robert Kleinberg, and Daniela Sab{\'{a}}n,
  editors, {\em Proceedings of the 25th {ACM} Conference on Economics and
  Computation, {EC} 2024, New Haven, CT, USA, July 8-11, 2024}, pages 782--805.
  {ACM}, 2024.

\bibitem[LS18]{lee2018online}
Euiwoong Lee and Sahil Singla.
\newblock Online submodular maximization: Beating 1/2 made simple.
\newblock In {\em Integer Programming and Combinatorial Optimization: 19th
  International Conference (IPCO)}, pages 342--355. Springer, 2018.

\bibitem[MMN24]{MMN-EC24}
Will Ma, Calum MacRury, and Pranav Nuti.
\newblock Online matching and contention resolution for edge arrivals with
  vanishing probabilities.
\newblock In Dirk Bergemann, Robert Kleinberg, and Daniela Sab{\'{a}}n,
  editors, {\em Proceedings of the 25th {ACM} Conference on Economics and
  Computation, {EC} 2024, New Haven, CT, USA, July 8-11, 2024}, page 159.
  {ACM}, 2024.

\bibitem[MMR24]{MaurasMR24}
Simon Mauras, Divyarthi Mohan, and Rebecca Reiffenh{\"{a}}user.
\newblock Optimal stopping with interdependent values.
\newblock In Dirk Bergemann, Robert Kleinberg, and Daniela Sab{\'{a}}n,
  editors, {\em Proceedings of the 25th {ACM} Conference on Economics and
  Computation, {EC} 2024, New Haven, CT, USA, July 8-11, 2024}, pages 246--265.
  {ACM}, 2024.

\bibitem[RCV25]{rajput2025trading}
Surbhi Rajput, Ashish Chiplunkar, and Rohit Vaish.
\newblock Trading prophets: How to trade multiple stocks optimally.
\newblock In {\em 2025 SIAM Symposium on Simplicity in Algorithms (SOSA)},
  pages 238--252. SIAM, 2025.

\bibitem[STW26]{STW-SODA26}
Enze Sun, Zhihao~Gavin Tang, and Yifan Wang.
\newblock Combinatorial philosopher inequalities.
\newblock In Kasper~Green Larsen and Barna Saha, editors, {\em Proceedings of
  the 2026 Annual {ACM-SIAM} Symposium on Discrete Algorithms, {SODA} 2026,
  Vancouver, BC, Canada, January 11-14, 2026}, pages 3872--3904. {SIAM}, 2026.

\end{thebibliography}
\end{document}